\documentclass[11pt]{article}
\usepackage[margin=.8in,left=.8in]{geometry}
\usepackage{amsthm,amssymb,amsmath,mathtools,adjustbox}
\usepackage[table]{xcolor}
\usepackage{enumitem}\setlist{nosep}
\usepackage{needspace}
\usepackage{mathrsfs}
\usepackage{tikz}\usetikzlibrary{cd}
\usepackage{hyperref}
\definecolor{darkblue}{rgb}{0.05,0.25,0.65}
\definecolor{darkgreen}{RGB}{20,140,10}
\definecolor{lightgray}{rgb}{0.9,0.9,0.9}
\definecolor{darkorange}{RGB}{200,100,5}
\definecolor{lightblue}{RGB}{243,250,255}
\hypersetup{colorlinks=true,linkcolor=darkblue,filecolor=darkblue,
 urlcolor=black,citecolor=darkblue,linktoc=page,
 pdftitle={Geometrical T-duality via superspace}}
\usepackage{cleveref}

\usepackage{stmaryrd}

\newtheorem{theorem}{Theorem}[section]
\newtheorem{lemma}[theorem]{Lemma}
\newtheorem{proposition}[theorem]{Proposition}
\newtheorem{corollary}[theorem]{Corollary}
\theoremstyle{definition}
\newtheorem{definition}[theorem]{Definition}

\newtheorem{example}[theorem]{Example}
\newtheorem{assumption}[theorem]{Assumption}
\newtheorem{remark}[theorem]{Remark}
\newcommand{\FR}{\mathbb{R}}
\newcommand{\differential}{\mathrm{d}}
\newcommand{\dd}{\mathrm{d}}

\newcommand{\CE}{\mathrm{CE}}
\newcommand{\FDGCA}{\mathbb{R}_\differential}
\newcommand{\frg}{\mathfrak{g}}
\newcommand{\shift}{\mathrm{s}}
\newcommand{\bas}{\mathrm{bas}}
\newcommand{\even}{\mathrm{even}}

\newcommand{\ten}{1\!0}

\newcommand{\Spin}{\mathrm{Spin}}
\newcommand{\cyc}{\mathrm{cyc}}

\newcommand{\str}{\mathrm{str}}
\newcommand{\tG}{\widetilde\Gamma}

\let\PLAINthebibliography\thebibliography
\renewcommand\thebibliography[1]{\PLAINthebibliography{#1}
 \setlength{\parskip}{0.5pt}\setlength{\itemsep}{0.5pt plus .3ex}}
\allowdisplaybreaks[2]
\begin{document}
\setlength{\abovedisplayskip}{3pt}
\setlength{\belowdisplayskip}{3pt}
\setlength{\abovedisplayshortskip}{-3pt}
\setlength{\belowdisplayshortskip}{3pt}
\title{Geometrical T-duality via Superspace}
\date{}
\maketitle

\vspace{-4em} 
\begin{center}
  \begin{minipage}[t]{0.35\textwidth}
    \centering
    \large Grigorios Giotopoulos${}^{\ast}$, \\[4pt]
    \footnotesize \texttt{gg2658@nyu.edu}
  \end{minipage}%
  \hspace{-2cm}
  \begin{minipage}[t]{0.35\textwidth}
    \centering
    \large Hisham Sati${}^{\ast \dagger}$ \\[4pt]
    \footnotesize \texttt{hsati@nyu.edu}
  \end{minipage}
  
  \vspace{1em} 
  
\end{center}
\vspace{1em} 


\thispagestyle{empty}

\vspace{-2em}
\begin{abstract}

\medskip
We extend the flat super-\(L_\infty\) blueprint of T-duality
from super-Minkowski cocycles to circle-symmetric type IIA
and IIB super-spacetimes carrying closed NS super 3-fluxes
with prescribed on-shell super-coframe expansions.
Circle reduction yields cocycles valued in
\(\cyc\,\mathfrak l B^2\mathrm U(1)\), whose T-duality
automorphism exchanges circle curvature and winding flux
while preserving the common horizontal flux.
This realizes the curvature--winding correspondence of
topological T-duality on superspace.

For super-spacetimes with identified reduced spin bundles over a common
nine-dimensional superspace, we prove that, under the bosonic supertorsion
constraints, this correspondence is equivalent to explicit transformation
rules for the super-coframes and NS flux components. These recover the
string-frame Buscher rules for the metric and local $B$-field, and further determine
the gravitino and dilatino transformations once a relative scale is
chosen. The imposition of the usual dilaton rule fixes this scale. We call this a \textit{super-geometric T-duality correspondence}.

Finally, from IIA data with a projectable spin structure and integral NS
flux, we construct the dual circle bundle and reconstruct its IIB
super-coframe, extending the topological T-dual reconstruction to the super-geometric setting.
\end{abstract}
\begin{center}\begin{minipage}{.88\textwidth}\tableofcontents\end{minipage}\end{center}

\medskip

\vfill

\hrule
\vspace{5pt}

{
\footnotesize
\noindent
\def\arraystretch{1}
\tabcolsep=0pt
\begin{tabular}{ll}
${}^*$\,
&
Mathematics, Division of Science; and
\\
&
Center for Quantum and Topological Systems,
\\
&
NYUAD Research Institute,
\\
&
New York University Abu Dhabi, UAE.  
\end{tabular}
\hfill
\href{https://ncatlab.org/nlab/show/Center+for+Quantum+and+Topological+Systems}{
\adjustbox{raise=-15pt}{
\includegraphics[width=3cm]{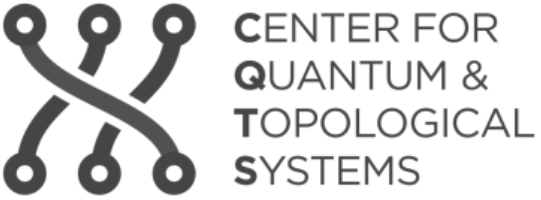}
}
}

\vspace{1mm} 
\noindent ${}^\dagger$\ Courant Institute for Mathematical Sciences, NYU, NY

\vspace{.2cm}

\noindent
The authors acknowledge the support by {\it Tamkeen} under the 
{\it NYU Abu Dhabi Research Institute grant} {\tt CG008}.
}

\newpage

\section{Introduction}
In this paper, we ask how the super-$L_\infty$-algebraic blueprint of
T-duality extends to curved super-spacetimes, and whether
its flux correspondence determines the geometric and
fermionic T-duality transformations. The super-$L_\infty$-algebraic T-duality of \cite{FiorenzaSatiSchreiber} (reviewed and expanded in \cite{GSS-T}) starts
with the type IIA and type IIB super-Minkowski algebras 
$$
\FR^{1,9\vert\mathbf{16}\oplus\overline{\mathbf{16}}}
 \qquad \mathrm{and} \qquad  \FR^{1,9\vert\mathbf{16}\oplus\mathbf{16}}\, ,
 $$
 viewed as
different central extensions of their common nine-dimensional
super-translation algebra $\FR^{1,8\vert\mathbf{16}\oplus\mathbf{16}}$. Their NS 3-cocycles $H_3^A$ and $H_3^B$ reduce to cocycles $(c_\bullet,-k_\bullet,h_\bullet)$, for $\bullet = A,B$, both
valued in the cyclification of the real Whitehead $L_\infty$-algebra of
$B^2\mathrm U(1)$, $\mathrm{cyc}\, b^2 \FR$. An automorphism of the latter exchanges the two extension cocycles,
while, equivalently, on the doubly extended correspondence algebra a Poincar\'e 2-form $P_2$ trivializes the
difference of the NS cocycles 
$$
\dd P_2 \, =\,  H_3^A - H_3^B\, .
$$
Thus, this is interpreted as a derivation of an ``infinitesimal'' and superized version of the rules of topological T-duality from \cite{BouwknegtEvslinMathai}. 

\smallskip 
After briefly recalling the details of the above description, the central extensions are replaced by principal circle bundles
of IIA/IIB super-spacetimes
$$
M_A
 \qquad \mathrm{and} \qquad  M_B\, ,
 $$
 equipped with super-coframes $(E_\bullet,\Psi_\bullet)$, over a common base $N$, and the Chevalley--Eilenberg algebras by algebras
of invariant differential superforms $\Omega^\bullet_{\mathrm{inv}}$. In other words, we enhance the \textit{topological} setup of \cite{BouwknegtEvslinMathai} to take place over \textit{super-manifolds} equipped with their \textit{physical} coframe and gravitino fields. The additional
\textit{geometric} content lies in prescribing the (invariant) \textit{on-shell} NS \textit{super}-flux expansions (Def. \ref{PrescribedFluxes})
and bosonic super-torsion constraints 
$$
\dd E_\bullet + \omega_\bullet  \wedge E_\bullet  = \big(\, \overline{\Psi}_\bullet \,\Gamma \, \Psi_\bullet \big)\, .
$$
Together these turn the reduced cocycle
matching under the automorphism above into a further constraint relation
for the super-coframes themselves. We derive the coframe, dilatino and winding-spinor rules
from this matching condition, up to a positive relative
scale, and obtain the scalar--dilatino identities by
differentiation. In particular, these include the
(string-frame) Buscher rules for the metric and $B$-field (Cor. \ref{LocalBuscher}, Lem. \ref{MetricBuscherRulesCoordinates}).

\smallskip 
The above results combine into Thm.~\ref{GeometricalTDuality}. Its hypotheses
include both supplied superspace geometries and their compatible
circle and spin data, and so it should be interpreted as a superspace T-duality equivalence criterion for such a pair.
Thm.~\ref{Reconstruction} supplies a complementary
reconstruction. Given the dual circle and flux
correspondence, it constructs the dual super-coframe
for any positive relative scale, together with the
associated fermionic shift. The IIA dilaton on-shell
identity supplies precisely the compatibility condition
required by the bosonic supertorsion constraint.
Cor.~\ref{Existence} constructs the previously supplied circle and
flux correspondence when the IIA spin structure is projectable and
the NS flux has integral periods,\footnote{For a smooth supermanifold \(X\) with body inclusion
\(j_X:X_{\mathrm{body}}\hookrightarrow X\), a closed
\(q\)-superform \(\omega\) has integral periods if
\(\int_\Sigma j_X^*\omega\in\mathbb Z\) for every smooth
integral \(q\)-cycle \(\Sigma\) in \(X_{\mathrm{body}}\).}
using the topological construction of
\cite[\S3.1]{BouwknegtEvslinMathai} and induced spin bundles.

\smallskip 
These results suggest that super-spacetime provides a natural
setting for geometric T-duality, extending both its tangent-space
super-\(L_\infty\)-algebraic formulation and its underlying
topological circle-bundle correspondence. The superspace
flux correspondence determines the geometric and fermionic
transformation rules, while the additional dilaton condition
recovers the conventional physical NS Buscher rules.
\begin{center}
\begin{tikzcd}[
  column sep=15pt,
  row sep=20pt,
  cells={nodes={
    rectangle,
    draw=none,
    align=center,
    inner sep=8pt,
    rounded corners=3pt
  }}
]
  &
  |[fill=gray!10]|
  \text{\shortstack{Super-geometric\\T-duality}}
  \ar[dl, "\text{extends}"']
  \ar[dr, "\text{extends}"]
  &
  \\
  |[fill=gray!10]|
  \text{\shortstack{Infinitesimal super-\(L_\infty\)\\T-duality}}
  &&
  |[fill=gray!10]|
  \text{\shortstack{Topological\\T-duality}}
\end{tikzcd}
\end{center}

\paragraph{Relevant literature.}
The closest approaches to ours are the following. Earlier superspace derivations include Kulik--Roiban's
dualization of the Green--Schwarz superstring, using
$\kappa$-symmetry and superspace constraints to determine
the superfield transformations \cite[\S\S3--4]{KulikRoiban}.
Hassan derives the spacetime fermion transformations using
the relative Lorentz transformation of dual vielbeins and
compatibility with spacetime supersymmetry \cite{Hassan}. Bandos--Julia obtain the bosonic superform rules by
extending the known component T-duality rules to superspace,
and then derive the fermionic supervielbein transformations
from compatibility with the NS-flux and supertorsion
constraints \cite[\S\S4--5]{BandosJulia}. Their treatment concerns only local superspace transformation
laws and their compatibility with supergravity constraints, while
the global circle-bundle and flux topology, including
topology change, is not considered there.
Waldorf formulates geometric T-duality using prescribed
relations between the base metrics, fibre metrics and
gerbe connections, and proves that these imply the local
Buscher rules \cite[\S\S3.2, 4.1--4.2]{Waldorf}. Waldorf's framework treats global topology, metrics and
gerbe connections on ordinary manifolds, without
superspace or fermionic transformation laws. Cavalcanti--Gualtieri obtain the metric and two-form Buscher
rules by transporting generalized metrics through the
T-duality isomorphism of invariant Courant algebroids
\cite[Ex.~4.6]{CavalcantiGualtieri}.

Here we instead begin with the NS-flux correspondence,
the prescribed on-shell superspace flux expansions and the
bosonic supertorsion constraints. Their component matching
forces the coframe and fermionic transformations, up to the relative scale, such that
the metric and NS-potential Buscher rules then follow
by passing to string-frame variables and local potentials.
Thus these Buscher rules are consequences of our on-shell
superspace hypotheses, rather than input transformation
laws. The conventional dilaton transformation remains
an additional scalar condition.

Our superspace correspondence retains the global topology of the
circle bundles. At the level of real cohomology, it recovers the image of
the Chern-class and fibre-integral exchange established
for integral NS flux by Bouwknegt--Evslin--Mathai
\cite{BouwknegtEvslinMathai}. See also Bunke--Schick's homotopy-theoretic
formulation of topological T-duality \cite{BunkeSchick}.
We leave a differential-cohomological treatment of quantized NS flux
on superspace for future work, along the lines of Waldorf's formulation
using bundle gerbes with connection \cite[Lem.~3.3.1, Def.~4.1.9 and \S5.1]{Waldorf}, and further the extension that includes (flux-quantized) RR-fields (cf. \S~\ref{OutlookSection}).

\paragraph{Conventions.}
We use the mostly-plus metric, eleven-dimensional real spinor pairing,
and degree/parity conventions of \cite{GSS-T,GSS-11D}. The real
eleven-dimensional $\Gamma$-matrices satisfy
$\Gamma_a\Gamma_b+\Gamma_b\Gamma_a=2\eta_{ab}\mathbf{1}$ for $a,b=0,\dots,10$, and we write
$\Gamma_{a_1\cdots a_p}=\Gamma_{[a_1}\cdots\Gamma_{a_p]}$ for their total antisymmetrization.
Forms of bidegrees
$(p,\sigma)$ and $(q,\tau)$ commute with sign
$(-1)^{pq+\sigma\tau}$. Products of forms below
are wedge products, usually with the wedge symbol suppressed.
Antisymmetrization has weight $1/p!$.

The dilaton parameter $\Phi$ and dilatino $\lambda$ retain the notation
of \cite{GS-IIA}. To distinguish the additional ten-to-nine-dimensional
circle radius from that dilaton, we denote the former by $r$. We write
$(E,\Psi)$ for the total-space super-coframe and $(e,\psi)$ for its
basic part. Hence these total-space fields are the fields denoted
$(e,\psi)$ when a single superspacetime is discussed in the source
papers. 
Our 10D IIA (super-)coframe conventions and related fields are in
the superspace version of the ``Kaluza--Klein frame''
(cf.~\cite[Eqs.~(2.10)--(2.13)]{Witten}), inherited from reduction
of 11D superspace supergravity as in \cite{GS-IIA}.
The corresponding normalization is used on the IIB side.

For any principal $S^1$-bundle $p\colon M\to N$ that appears, we take
$S^1=\FR/\mathbb Z$ and normalize the fundamental vector field $K$
so that its flow is $x\mapsto x\cdot[t]$ at time $t$. Thus each orbit
traverses its fiber once in the positive direction as $t$ runs from
$0$ to $1$. The connection $1$-form $\theta$ satisfies $\theta(K)=1$,
so that, with the fibers oriented by \(K\), $p_*\theta=1=\theta(K)$ and the (descended) curvature $f=\dd \theta$ represents its Chern class
$c_1(M)_{\FR}$. More generally, with this orientation, fiber integration of an
invariant form $H$ is characterized by $p^*(p_*H)=\iota_KH$.

\section{From supercocycles to geometrical T-duality}

\subsection{From the flat cocycles to principal-circle supermanifolds}

\subsection*{The flat tangent superspace correspondence.}
The NS cocycles on the type IIA and type IIB super-translation algebras
satisfy the rational topological T-duality relations of
\cite[\S3.1, Eqs.~(3.2)--(3.6)]{BouwknegtEvslinMathai}. We recall their construction
from \cite[\S3]{GSS-T}, following \cite[Rem.~5.4 and Prop.~6.2]{FiorenzaSatiSchreiber}.

\paragraph{The two extensions and their pullback.}
Let $\frg_9=\FR^{1,8\vert\mathbf{16}\oplus\mathbf{16}}$ be the
nine-dimensional super-translation algebra with CE algebra
\[
 \CE(\frg_9)\,=\,\FDGCA[e^i,\psi^\alpha]\big/
 \big(\dd\psi=0,\ \dd e^i=\overline\psi\Gamma^i\psi\big)\,,
\]
where $i=0,\ldots,8$ and $\alpha=1,\ldots,32$. The generators
$e^i$ and $\psi^\alpha$ have degree one and intrinsic parity even
and odd, respectively. On $\frg_9$ consider the two $2$-cocycles
\[
 c_A\,:=\,\overline\psi\Gamma_9^A\psi,\qquad
 c_B\,:=\,\overline\psi\Gamma_9^B\psi\,,
\]
where, in the eleven-dimensional spinor conventions of
\cite[Eq.~(127) and Rem.~3.4]{GSS-T}, the type IIA and IIB operators are
\[
 \Gamma_i^A\,=\,\Gamma_i^B\,=\,\Gamma_i,\qquad
 \Gamma_9^A\,=\,\Gamma_9,\qquad
 \Gamma_9^B\,:=\,\Gamma_9\Gamma_{\ten},\qquad (\Gamma_9^B)^2\,=\,-1\,.
\]

The central extensions of $\frg_9$ classified by $c_A$ and $c_B$
are the ten-dimensional type IIA and type IIB super-translation
algebras, respectively \cite[Exs.~3.3 and~3.6]{GSS-T}. That is, dually, they are identified via their CE algebras
\[
 \begin{aligned}
 \CE(\frg_{10}^{\mathrm{IIA}})
 \,=\,\CE(\frg_9)[e_A^9]\big/\big(\dd e_A^9=c_A\big)\quad \quad \mathrm{and} \qquad  \CE(\frg_{10}^{\mathrm{IIB}})
 \,=\,\CE(\frg_9)[e_B^9]\big/\big(\dd e_B^9=c_B\big)\,.
 \end{aligned}
\]
In terms of the ten-dimensional chiral spinor representations
\cite[Eqs.~(119) and~(128)]{GSS-T}, these are
\[
 \frg_{10}^{\mathrm{IIA}}\,=\,\FR^{1,9\vert\mathbf{16}\oplus\overline{\mathbf{16}}},
 \qquad
 \frg_{10}^{\mathrm{IIB}}\,=\,\FR^{1,9\vert\mathbf{16}\oplus\mathbf{16}}\,.
\]

Upon restriction to $\Spin(1,8)$, the type IIA and type IIB
spinor representations are identified by
\cite[Eq.~(123)]{GSS-T}
\begin{align}
\label{9DSpinorRepIdentification}
 \iota_\pm\, : \, 
 \mathbf{16}\oplus\overline{\mathbf{16}}
 &\longrightarrow
 \mathbf{16}\oplus\mathbf{16} 
 \\
 (\epsilon_+,\epsilon_-)
 &\longmapsto
 (\epsilon_+,\pm\Gamma_9\epsilon_-) \nonumber
\end{align}
This is $\Spin(1,8)$-equivariant since $\Gamma_9$ commutes
with $\Gamma_{ij}$ for $i,j=0,\ldots,8$, and preserves the
transverse supertranslation bracket since
\[
 \overline{(\pm\Gamma_9u_-)}\,\Gamma^i(\pm\Gamma_9v_-)
 \,=\,
 -\overline{u_-}\,\Gamma_9\Gamma^i\Gamma_9v_-
 \,=\,
 \overline{u_-}\,\Gamma^iv_-\,.
\]
Together with the identity on transverse translations,
it therefore identifies the two nine-dimensional quotient
Lie superalgebras.
\footnote{Either sign is allowed. We use this freedom
when fixing the residual sector signs in
Prop.~\ref{QuadraticMatching}.}
Choosing corresponding odd generators
$Q_{B,\alpha}=\iota_\pm(Q_{A,\alpha})$ gives
$\iota_\pm^*\psi_B^\alpha=\psi_A^\alpha$ for their dual
Chevalley--Eilenberg generators. This is the sense in which
we use the same generator $\psi$ in both presentations, while
the central generators $e_A^9$ and $e_B^9$ remain distinct.

Taking the pullback of these two central extensions over $\frg_9$ gives
the flat correspondence superspace
\cite[Def.~3.20, Eq.~(154)]{GSS-T}
\[
 \begin{tikzcd}[row sep=-1pt,column sep=38pt]
 &\frg_{10}^{\mathrm{IIA}}\times_{\frg_9}\frg_{10}^{\mathrm{IIB}}
      \ar[dl,"q_A"'{pos=0.4}]\ar[dr,"q_B"{pos=0.4}]&\\
 \frg_{10}^{\mathrm{IIA}}\ar[dr,"p_A"']&&
 \frg_{10}^{\mathrm{IIB}} \,,
 \ar[dl,"p_B"]\\
 &\frg_9&
 \end{tikzcd}
\]
defined by the doubly centrally extended CE algebra
$$
\CE(\frg_9)\big[e_A^9,e_B^9\big]\big/  \big(\dd e_A^9=c_A,\, \dd e_B^9=c_B\big)\, . 
$$ In particular the two
pullbacks of each $e^i$ and each $\psi^\alpha$ coincide.

\paragraph{The NS cocycles and their classifying algebras.}
The real Whitehead $L_\infty$-algebra of the bundle gerbe classifying
space $B^2\mathrm U(1)$ has the presentation
\[
 \mathfrak l B^2\mathrm U(1)\,\cong\,b^2\FR \, ,\]
given dually by
 \[
\CE(b^2\FR)\,\cong\,\FDGCA[\omega_3]/(\dd\omega_3=0)\,.
\]
Thus a morphism 
\begin{align*}
\frg&\longrightarrow  b^2\FR \\
H_3&\, \, \longmapsfrom\, \,  \omega_3
\end{align*} is specified dually
by the image of $\omega_3$, hence an even closed CE
$3$-cochain on $\frg$ \cite[Ex.~2.6]{GSS-T}.
For the two extensions above, these morphisms send $\omega_3$ to
the respective flat NS cocycles \cite[Props.~3.13 and~3.15, Eqs.~(141) and~(144)]{GSS-T}
\begin{align}\label{FlatNSCocycles}
 H_3^A\,=\,\big(\,\overline\psi\Gamma_a^A\Gamma_{\ten}\psi\big)e_A^a,
 \qquad H_3^B\,=\,\big(\,\overline\psi\Gamma_a^B\Gamma_{\ten}\psi\big)e_B^a \,,
\end{align}
where $a=0,\ldots,9$ and pullback from $\frg_9$ is understood on each extension, so that  $e_A^i=e_B^i=e^i$ for $i=0,\cdots,8$.

Reduction along $p_A$ or $p_B$ gives a cocycle on $\frg_9$ with
values in the cyclification \cite[Prop.~2.25 and Ex.~2.27]{GSS-T}
\begin{align}\label{CycB2}
 \CE\big(\cyc\,b^2\FR\big)
 \,\cong\,
 \FDGCA[\omega_2,\widetilde\omega_2,\omega_3]
 \big/\big(\dd\omega_2=\dd\widetilde\omega_2=0,\
             \dd\omega_3=\omega_2\widetilde\omega_2\big)\,,
\end{align}
where $\widetilde\omega_2=\shift\omega_3$. More specifically, expanding 
$$
H_3^\bullet=h_\bullet+e_\bullet^9 k_\bullet,\qquad \bullet=A,B\, , 
$$
so that $(p_\bullet)_*H_3^\bullet=k_\bullet$, by
\cite[Prop.~2.25, Eq.~(45)]{GSS-T}, reduction along either extension
gives the CE morphism
\[
 \begin{aligned}
 \mathrm{red}_{e_\bullet^9}(H_3^\bullet)\colon
 \CE\big(\cyc\,b^2\FR\big)&\longrightarrow\CE(\frg_9),\\
 (\omega_2,\widetilde\omega_2,\omega_3)&\longmapsto(c_\bullet,-k_\bullet,h_\bullet)\,.
 \end{aligned}
\]

Finally, we recall that $\cyc\,b^2\FR$ enjoys the ``T-duality
involution'' $\tau$ of \cite[Ex.~2.27, Eq.~(51)]{GSS-T}
$$
\tau \, : \, \cyc\,b^2\FR \xrightarrow{\quad \sim \quad } \cyc\,b^2\FR\, ,
$$
which acts explicitly by swapping the 2-cocycles
\begin{align}\label{CycAutomorphism}
 \tau^*\omega_2\,=\,-\widetilde\omega_2,\qquad
 \tau^*\widetilde\omega_2\,=\,-\omega_2,\qquad
 \tau^*\omega_3\,=\,\omega_3\,.
\end{align}
With these ingredients at hand, it is straightforward to check the following blueprint of the (rational) topological T-duality relations holds in this setting of the tangent-space-wise physical supersymmetry algebras.
\Needspace{16\baselineskip}

\begin{lemma}[\bf Flat NS T-duality correspondence]\label{FlatNSCorrespondence}
The following equivalent conditions hold for the flat type IIA and
type IIB NS cocycles.
\begin{itemize}[leftmargin=.85cm,topsep=3pt,itemsep=3pt]
\item[\bf (i)] Their reductions are exchanged by the T-duality
involution:
\[
 \mathrm{red}_{e_B^9}\big(H_3^B\big)\,=\,
 \mathrm{red}_{e_A^9}\big(H_3^A\big)\circ\tau^*\,.
\]
Explicitly, on the generators $(\omega_2,\widetilde\omega_2,\omega_3)$ the IIA and IIB reductions
take the values $(c_A,-c_B,h_3)$ and $(c_B,-c_A,h_3)$, respectively.
\item[\bf (ii)] ``Fiber integration'' gives the opposite extension
cocycle, and the horizontal cochains agree:
\[
 (p_A)_*H_3^A\,=\,c_B,\qquad (p_B)_*H_3^B\,=\,c_A,\qquad
 h_A\,=\,h_B\,.
\]
\item[\bf (iii)] With $h_3=\big(\,\overline\psi\Gamma_i\Gamma_{\ten}\psi\big)e^i$
on $\frg_9$, the two fluxes have the decompositions
\begin{align}\label{FlatHFluxes}
 H_3^A\,=\,p_A^*h_3+e_A^9p_A^*c_B,\qquad
 H_3^B\,=\,p_B^*h_3+e_B^9p_B^*c_A,\qquad
 \dd h_3\,=\,-c_Ac_B\,.
\end{align}
\item[\bf (iv)] On the pullback superalgebra the Poincar\'e
$2$-cochain $P_2=q_B^*e_B^9\,q_A^*e_A^9$ satisfies
\begin{align}\label{FlatPoincare}
 q_A^*H_3^A-q_B^*H_3^B\,=\,\dd P_2\,.
\end{align}
\end{itemize}
\end{lemma}
For the flat flux decomposition see \cite[Rem.~3.17, Eqs.~(148)--(150)]{GSS-T}, and
for the Poincar\'e identity see \cite[Prop.~3.21, Eqs.~(155)--(156)]{GSS-T}.
The equivalence with the base and cyclification descriptions is
\cite[Def.~3.24, Lem.~3.25 and Cor.~3.26]{GSS-T}. That these conditions are all equivalent is formal, by the same CE-algebra calculation underlying Lem. \ref{NSCorrespondence} below.

\subsection*{The correspondence on supermanifolds}
\paragraph{Reduction of closed super 3-forms.}

Let $p:M\longrightarrow N$ be a principal $S^1=\FR/\mathbb Z$ bundle
of smooth supermanifolds. Let $K$ be its (period-one) fundamental vector
field and $\theta$ an (invariant) connection so $\iota_K\theta=1$, with (basic) curvature $f=\dd\theta$. All forms in what follows have
intrinsic even parity unless specified otherwise. Pullbacks of basic
forms will be left implicit when no ambiguity results.

The following is standard and it is
the case $\mathfrak h=b^2\FR$ of \cite[Prop.~2.2]{GS-IIA}, but we include it for completeness.

\begin{lemma}[\bf Circle reduction of a closed super 3-flux]\label{Reduction}
For an invariant closed $H_3\in\Omega^3_{\even}(M)$, the forms
\begin{align}\label{ReducedFields}
 k_2:=\iota_KH_3,\qquad h_3:=H_3-\theta k_2
\end{align}
are basic and satisfy
\begin{align}\label{ReducedBianchis}
 \dd f=0,\qquad \dd k_2=0,\qquad \dd h_3=-fk_2.
\end{align}
Conversely, forms on $N$ satisfying \eqref{ReducedBianchis}, with
$f=\dd\theta$, determine the invariant closed form
$H_3=h_3+\theta k_2$ on $M$.
\end{lemma}
\begin{proof}
Cartan's formula and invariance give
$\dd k_2 = \dd\iota_KH_3=L_KH_3-\iota_K\dd H_3=0$.
The forms \(k_2\) and \(h_3\) are invariant because
\(H_3\) and \(\theta\) are invariant and
\(\mathcal L_K\) commutes with \(\iota_K\).
Moreover,
\(\iota_Kk_2=\iota_Kh_3=0\), so both forms are basic
and descend to \(N\). Differentiating the
decomposition $H_3 = h_3 + \theta k_2$ yields
$0=\dd H_3=\dd h_3+fk_2-\theta\dd k_2$.
The converse follows by the same calculation. Pullback along $p$ is
injective on forms, since a principal bundle admits local sections,
so these identities hold on the base itself.
\end{proof}

The reduced flux of Lem.~\ref{Reduction} is the DGCA map
\begin{align}\label{ReducedCocycle}
 \mathrm{red}_{\theta}(H_3)\, : \,  \CE\big(\cyc\,b^2\FR\big)
 &\longrightarrow\Omega^\bullet(N)\\ 
(\omega_2,\widetilde\omega_2,\omega_3)\, \, &\longmapsto (f,-k_2,h_3) \, \nonumber
\end{align}
dual to a map of $L_\infty$-algebroids
$$
TN \longrightarrow \mathrm{cyc}\, b^2\FR\, . 
$$
Conversely, for the supplied circle bundle and connection
satisfying \(p^*f=\dd\theta\), the ``oxidation'' of such
a map recovers the invariant closed \(3\)-form on \(M\),
viewed as the DGCA map
\begin{align*}
H_3\colon\CE(b^2\FR)&\longrightarrow\Omega^\bullet(M)
\\
\omega_3&\,\, \mapsto p^*h_3+\theta\,p^*k_2\,,
\end{align*}
dual to a map $TM \rightarrow b^2 \FR$. Indeed \eqref{ReducedBianchis} is exactly the condition
that \eqref{ReducedCocycle} commute with differentials.

Suppose two such principal bundles $p_A:M_A\to N$ and $p_B:M_B\to N$
are supplied, with invariant connections $\theta_A,\theta_B$, closed
invariant forms $H_3^A,H_3^B$, and reduced data $(f_\bullet,k_\bullet,h_\bullet)$.
Their correspondence superspace is the pullback
\[
\begin{tikzcd}[row sep=1pt, column sep=38pt]
  & M_A \times_N M_B
    \ar[dl, "q_A"'{pos=0.4}]
    \ar[dr, "q_B"{pos=0.4}] & \\
  M_A
    \ar[dr, "p_A"'{pos=0.5}]
  &&
  M_B
    \ar[dl, "p_B"{pos=0.5}] \\
  & N &
\end{tikzcd}
\]
with its Poincar\'e super 2-form
$P_2:=q_B^*\theta_B\,q_A^*\theta_A$.

In such a setup, the following lemma is the invariant-superform counterpart of
Lem.~\ref{FlatNSCorrespondence}, as in the super-$L_\infty$ correspondence of
\cite[Prop.~6.2]{FiorenzaSatiSchreiber} and
\cite[Lem.~3.25 and
Cor.~3.26]{GSS-T}.
For ordinary circle bundles, the same flux decomposition and
Poincar\'e-form identity appear in
\cite[\S3.1, Eqs.~(3.2)--(3.6)]{BouwknegtEvslinMathai},
with the corresponding choice of signs.

\begin{lemma}[\bf Equivalent NS correspondence conditions]\label{NSCorrespondence}
The following conditions are equivalent:
\begin{itemize}[leftmargin=.85cm,topsep=3pt,itemsep=3pt]
\item[\bf (i)] The reduced cocycles match strictly under cyclification
T-duality:
\[
 \mathrm{red}_{\theta_B}\big(H_3^B\big)\,=\,
 \mathrm{red}_{\theta_A}\big(H_3^A\big)\circ\tau^*\,.
\]
\item[\bf (ii)] On $N$, one has
\begin{align}\label{BasicMatching}
 f_B=k_A,\qquad k_B=f_A,\qquad h_B=h_A.
\end{align}
\item[\bf (iii)] There is a common basic $h_3$ such that
\begin{align}\label{CommonBasicForm}
 H_3^A=h_3+\theta_A f_B,\qquad
 H_3^B=h_3+\theta_B f_A,\qquad
 \dd h_3=-f_Af_B.
\end{align}
\item[\bf (iv)] On the correspondence superspace,
\begin{align}\label{PoincareIdentity}
 q_A^*H_3^A-q_B^*H_3^B=\dd P_2.
\end{align}
\end{itemize}
\end{lemma}
\begin{proof}
Equality of the DGCA maps is equality on the three free generators of
\eqref{CycB2}. Substitution of \eqref{CycAutomorphism} and
\eqref{ReducedCocycle} gives exactly \eqref{BasicMatching}, while
Lemma~\ref{Reduction} identifies this with \eqref{CommonBasicForm}.
On the correspondence superspace,
$\dd P_2=f_B\theta_A-\theta_Bf_A$, proving (iii)$\Rightarrow$(iv).

Conversely, contract \eqref{PoincareIdentity} with the two independent
fundamental vector fields of the $S^1\times S^1$ bundle. Contraction
with $K_A$ gives $k_A=f_B$; contraction with $K_B$ gives
$-k_B=-f_A$. After these identities, the remaining horizontal
component gives $h_A=h_B$. Injectivity of pullback to the correspondence
bundle makes these equalities on $N$, which proves the converse.
\end{proof}

This leads to the following definition of (rational) T-duality correspondences of super-manifolds, extending that of \cite{BouwknegtEvslinMathai} in a straightforward manner.

\begin{definition}[\bf Supermanifold T-duality correspondence]\label{SupermanifoldCorrespondence}
Two principal circle bundles of supermanifolds
$p_A:M_A\to N$ and $p_B:M_B\to N$, equipped with invariant
connections $\theta_A,\theta_B$ and invariant closed super
$3$-forms $H_3^A,H_3^B$ of even parity, are in
\emph{T-duality correspondence} if any, hence all, of the
equivalent conditions of Lem.~\ref{NSCorrespondence} hold.
\end{definition}

Although this extends the setting of
\cite{BouwknegtEvslinMathai} to supermanifolds (disregarding the integrality condition on $H_3^\bullet$ for the moment), the underlying
topological constructions remain parallel to those on their bosonic bodies:
the odd directions introduce no additional underlying topology,
and the de Rham cohomology of a smooth supermanifold agrees with
that of its body. For the body inclusion \(j:N_{\mathrm{body}}\hookrightarrow N\),
restriction induces the canonical isomorphism \cite[Thm.~3.13]{Noja}
\[
j^*:H^\bullet_{\mathrm{dR}}(N)
 \xrightarrow{\;\cong\;}
 H^\bullet_{\mathrm{dR}}(N_{\mathrm{body}})
\,.
\]
Throughout, we use this isomorphism when comparing super
de Rham classes with real characteristic classes on the body.
In particular, a closed superform has integral periods
when its restricted class lies in the image of
\(H^\bullet(N_{\mathrm{body}};\mathbb Z)\) in
\(H^\bullet_{\mathrm{dR}}(N_{\mathrm{body}})\).
All identities between differential forms themselves
are understood on the indicated supermanifolds.

The additional content here is the imposition
of physical supergeometric constraints on the T-duality
correspondences under consideration. These constraints are guided by the infinitesimal,
super-$L_\infty$-algebraic T-duality correspondence of
\cite{FiorenzaSatiSchreiber,GSS-T}. Here ``infinitesimal'' refers
to the flat supertranslation Lie algebras modeling the tangent
superspaces, together with their distinguished cocycles.
The passage to curved superspace, formulated through super-Cartan
geometry (cf.~\cite[\S2.2]{GSS-11D}, \cite[\S3]{GS-IIA}
and the survey \cite{GSS-Survey}), replaces the CE generators (equiv. the flat super-coframe) 
by a curved super-coframe and extends the distinguished cocycles to
super-fluxes with prescribed coframe components, subject to
the supergravity torsion and Bianchi identities of the same form as the flat ones. It is this additional geometric
structure that makes the flux correspondence constrain the
super-coframes themselves.

\Needspace{12\baselineskip}
\subsection{Type II superspace geometries and prescribed NS super-fluxes}
\subsection*{Invariant adapted super-coframes}

Recall from \cite[Def.~2.74]{GSS-11D} that a super-spacetime
of type $(1,d\vert\mathbf N)$ is a smooth supermanifold $M$
equipped with a super-Cartan geometry modeled on
$\FR^{1,d\vert\mathbf N}$, with vanishing bosonic supertorsion (see also \cite{GSS-Survey}). Concretely, its geometric data
consist of a principal $\Spin(1,d)$ bundle $P\to M$,
a spin connection $\omega$, and a super-coframe giving
an isomorphism
\[
 (E,\Psi)\colon TM
 \xrightarrow{\;\;\cong\;\;}
 P\times_{\Spin(1,d)}\FR^{1,d\vert\mathbf N}.
\]
Locally, $(E,\Psi,\omega)$ are related on overlaps by
$\Spin(1,d)$ transformations.

Here we consider type IIA and type IIB super-spacetimes
$M_A$ and $M_B$, modeled respectively on
\[
 \FR^{1,9\vert\mathbf{16}\oplus\overline{\mathbf{16}}}
 \qquad\text{and}\qquad
 \FR^{1,9\vert\mathbf{16}\oplus\mathbf{16}},
\]
both of dimension $(10\vert32)$, fibered as principal
circle bundles over a common supermanifold $N$
of dimension $(9\vert32)$.
All local formulas below are written in invariant adapted
spin frames and patch under the reduced bundle identifications
specified in Ass.~\ref{GeometricData}.

\begin{assumption}[\bf On-shell geometric data]\label{GeometricData}
The physical setting is that of the on-shell IIA and IIB superspace
supergravity formulations, regarded through their circle reductions
over a common nine-dimensional superspace $N$(cf.~\cite[Thm.~3.4]{GS-IIA} and
\cite[\S\S2.1, 5.1]{BandosJulia}).
The following fields are their geometric and scalar field data, with the on-shell
supergravity constraints specified below, and are therefore not
arbitrary super-coframes and superfunctions. We isolate the geometric
NS sector used in this article:
\smallskip 
\begin{enumerate}[label=\textbf{(\roman*)},leftmargin=*,itemsep=2pt]
\item \textbf{Invariant adapted superspace geometry.}
The circle reductions are understood globally: the $S^1$-actions
lift to the background spin principal bundles $P_\bullet$, commute with their right
Spin actions, and preserve the supergeometric data. In particular,
the spin structures are projectable, and their reductions along
the normalized spacelike circle directions descend to principal
$\Spin(1,8)$ bundles on $N$(cf.~\cite[\S4, before Thm.~4.1]{AmmannBar}
and \cite[\S2]{Ammann}).

On each total space, let $(E_\bullet,\Psi_\bullet,\omega_\bullet)$
be an invariant super-coframe and spin connection, in the
partially fixed gauge of \cite[\S3, Eq.~(22)]{GS-IIA}: the
$S^1$-symmetry is expressed intrinsically by vanishing Kosmann Lie
derivatives, while in this gauge by
\[
 \mathcal L_{K_\bullet}E_\bullet
 =\mathcal L_{K_\bullet}\Psi_\bullet
 =\mathcal L_{K_\bullet}\omega_\bullet=0\, ,
\]
and they satisfy the usual bosonic supertorsion constraint
\begin{align}\label{TorsionConstraint}
 \dd E_\bullet^a+\omega_\bullet{}^a{}_b E_\bullet^b
 \, =\, \overline\Psi_\bullet\Gamma_\bullet^a\Psi_\bullet \, .
\end{align}
In the above adapted partial gauge, which breaks the $10D$ Spin structures down to $\mathrm{Spin}(1,8)\hookrightarrow \mathrm{Spin}(1,9)$, applying the coframe and connection reduction
of \cite[\S3, Eqs.~(23)--(28)]{GS-IIA} to the present
ten-to-nine-dimensional spacelike circle reduction, their
decompositions are
\begin{align}\label{AdaptedCoframes}
 E_\bullet^i=e_\bullet^i,\qquad
 E_\bullet^9=r_\bullet\theta_\bullet,\qquad
 \Psi_\bullet=\psi_\bullet+\chi_\bullet\theta_\bullet,
 \qquad i=0,\ldots,8.
\end{align}
Here $e_\bullet,\psi_\bullet,r_\bullet,\chi_\bullet$ are basic fields pulled back from $N$, with
$r_\bullet$ even with positive body and $\chi_\bullet$ an odd superfunction valued in the corresponding $\mathrm{Spin}(1,8)$-representation $\mathbf{16}\oplus\mathbf{16}$. In particular, the pairs $(e_\bullet,\psi_\bullet)$ are
super-coframes on $N$.

\item \textbf{Compatibility of the reduced spin bundles.}
We assume that the two principal $\Spin(1,8)$ bundles on $N$
obtained by the reductions in \textup{(i)} are isomorphic,
and choose identifications
\[
 P_A^{\mathrm{red}}/S^1\,\cong \,P_N
 \, \cong \,  P_B^{\mathrm{red}}/S^1
\]
of their reduced $\Spin(1,8)$ principal bundles. These identify
the associated vector and spinor bundles, but not their coframe fields which are compared separately below.

\item \textbf{Comparison over the common base.}
In local frames compatible with the bundle identifications in
\textup{(ii)}, the two basic super-coframes are related by
\begin{align}\label{UnrestrictedComparison}
 e_B^i
 &=M^i{}_j e_A^j+U^i{}_\alpha\psi_A^\alpha,
 &
 \psi_B
 &=S\psi_A+V_i e_A^i.
\end{align}
Here $M,S$ are even and locally invertible, while $U,V$ are odd.
This is the general local comparison of the two super-coframes.

\item \textbf{Dilaton and dilatino fields.}
The geometric sector of each 10D superspace supergravity carries invariant dilaton
and dilatino fields $\Phi_\bullet,\lambda_\bullet$. The dilaton is an even scalar superfield with positive body.
The dilatino is an odd spinorial superfield, with the
ten-dimensional representation convention specified in
Def.~\ref{PrescribedFluxes}, while under the reduced
\(\Spin(1,8)\)-action, it transforms in the same
representation as the fermionic coframe. 
\end{enumerate}
\end{assumption}

\begin{remark}[\bf The dilaton differential identity]\label{ScalarIdentityRole}
The on-shell relation between the dilaton differential and the
dilatino is
\[
 \dd\Phi_\bullet=(\partial_a^\bullet\Phi_\bullet)E_\bullet^a
 +2\overline\Psi_\bullet\Gamma_{\ten}\lambda_\bullet,
 \qquad \bullet=A,B.
\]
For the IIA prescription, see e.g. \cite[Thm.~3.4, Eq.~(36)]{GS-IIA}, and for the IIB, see e.g. \cite[Eq. (3.9)]{CederwallEtAl}. This can be considered as an addition to our assumption to start with, but
it is worth noting that it is also a consequence
of T-duality matching for two \textit{prescribed geometries}
(Cor.~\ref{DerivedScalarIdentities}). Nevertheless, in reconstruction from A-side
data, its A-side instance is instead the necessary and sufficient
condition for the reconstructed coframe to satisfy the bosonic
supertorsion constraint, and may therefore be assumed when seeking
a geometric T-dual superspacetime
(Thm.~\ref{Reconstruction} and Cor. \ref{Existence}).
\end{remark}

\Needspace{9\baselineskip}
\subsection*{The prescribed three-superforms}
\begin{definition}[\bf On-shell geometric NS data]
\label{PrescribedFluxes}
Relative to Ass.~\ref{GeometricData}, the geometric NS part
of the on-shell superspace prescriptions consists of a closed
and invariant even super-$3$-form $H_3^\bullet$ on each
$M_\bullet$, for $\bullet=A,B$, with prescribed super-coframe
expansion\footnote{The
IIB dilatino uses the contragredient spin representation relative
to the inherited pairing, agreeing with the usual action on the
reduced $\Spin(1,8)$ subgroup; cf.~\cite[``Subtleties with type IIB
Clifford elements'']{GSS-T}.}
\begin{align}\label{HExpansion}
 H_3^\bullet
 ={}\frac1{3!}(H_3^\bullet)_{abc} E_\bullet^aE_\bullet^bE_\bullet^c
 +\big(\,\overline\Psi_\bullet\tG^\bullet_{ab}\lambda_\bullet\big) E_\bullet^aE_\bullet^b +
 \Phi_\bullet\big(\,\overline\Psi_\bullet
\Gamma_a^\bullet\Gamma_{\ten}\Psi_\bullet\big) E_\bullet^a\,,
\end{align}
where
\begin{align}\label{DilatinoMatrices}
 \tG^A_{ab}=\Gamma_{ab},\qquad
 \tG^B_{ij}=\Gamma_{ij},\qquad
 \tG^B_{i9}=-\Gamma_i\Gamma_9^B
           =-\Gamma_i\Gamma_9\Gamma_{\ten}\,.
\end{align}
\end{definition}
The IIA expansion is exactly the NS super-flux prescription in
\cite[Thm.~3.4, Eq.~(35)]{GS-IIA}.
For the IIB NS super-flux prescription, see
\cite[Eq.~(3.9)]{CederwallEtAl} and
\cite[Eq.~(5.4)]{BandosJulia}.\footnote{These references use
Einstein-frame, spinor and dilaton/dilatino conventions differing
from ours, and so comparison with \eqref{HExpansion} is up to the
corresponding convention and field redefinitions.}
Here ``on-shell'' identifies the origin of these prescriptions
in the full physical supergravity formulations.

At the same time, the super--Cartan geometric nature of our super-spacetimes, whereby each tangent space is identified with the corresponding flat model Super--Minkowski spacetime, e.g.,
$$
(e,\psi)|_{x} \, : \, T_{x}M_A \xrightarrow{\quad \sim \quad } \FR^{1,9\vert \mathbf{16}\oplus\overline{\bf{16}}}
$$
allows to interpret this class of super-fluxes as the (on-shell) curved and global extensions of the tangent-space wise cocycles from \eqref{FlatNSCocycles}. Together with Lem.~\ref{FlatNSCorrespondence}, this motivates
the following geometric refinement of
Def.~\ref{SupermanifoldCorrespondence}, in which the fluxes
are constrained by the \textit{physical} superspace geometry. Whence the former is rendered a topological shadow of the latter, as intuitively expected.

\begin{definition}[\bf Super-geometric T-duality correspondence]
\label{SuperGeometricCorrespondence}
Two type IIA and type IIB principal-circle super-spacetimes
$$
p_\bullet\, :\, M_\bullet\to N \, ,
$$ 
equipped with the invariant geometric $(E_\bullet,\Psi_\bullet)$ and
scalar $(\Phi_\bullet,\lambda_\bullet)$ field data of Ass.~\ref{GeometricData} and the NS
super-fluxes $H_3^\bullet$ of Def.~\ref{PrescribedFluxes}, are in
\emph{super-geometric T-duality correspondence} if their
underlying principal circle bundles, supplied with the induced connections
$\theta_\bullet$, are in T-duality
correspondence in the sense of
Def.~\ref{SupermanifoldCorrespondence}.
\end{definition}

Towards studying the explicit field relations implied in such super-geometric T-duality pairs, we first reduce their invariant super-3-fluxes down to the common base $N$.

\begin{lemma}[\bf Reduced coframe expansions]\label{ReducedExpansions}
Write $f_{\bullet,ij}$ for the purely $e_\bullet$ coefficient of the
circle curvature, and abbreviate $e^{i_1\cdots i_p}=e^{i_1}\cdots e^{i_p}$.
Then the reduced forms of Lem.~\ref{Reduction} are
\begin{align}
 f_\bullet={}&\frac12f_{\bullet,ij}e_\bullet^{ij}
 +\frac2{r_\bullet^2}\big(\,\overline\psi_\bullet\Gamma_i\chi_\bullet\big)e_\bullet^i
 +\frac1{r_\bullet}\overline\psi_\bullet\Gamma_9^\bullet\psi_\bullet,
 \label{fExpansion}\\
 h_\bullet={}&\frac1{3!}(H_3^\bullet)_{ijk}e_\bullet^{ijk}
 +\big(\,\overline\psi_\bullet\Gamma_{ij}\lambda_\bullet\big)e_\bullet^{ij}
 +\Phi_\bullet\big(\,\overline\psi_\bullet\Gamma_i\Gamma_{\ten}\psi_\bullet\big)e_\bullet^i,
 \label{hExpansion}\\
 k_\bullet={}&\left(\frac{r_\bullet}{2}(H_3^\bullet)_{9ij}
           +\overline\chi_\bullet\Gamma_{ij}\lambda_\bullet\right)e_\bullet^{ij}
 +2r_\bullet\big(\,\overline\psi_\bullet\tG^\bullet_{i9}\lambda_\bullet\big)e_\bullet^i
 -2\Phi_\bullet\big(\,\overline\psi_\bullet\Gamma_i\Gamma_{\ten}\chi_\bullet\big)e_\bullet^i
 +r_\bullet\Phi_\bullet\overline\psi_\bullet
                             \Gamma_9^\bullet\Gamma_{\ten}\psi_\bullet.
 \label{kExpansion}
\end{align}
Moreover, with the basic spin connection in the first equation,
\begin{align}\label{ReducedTorsionAndRadius}
 \dd e_\bullet^i
+\omega_{\bullet,\bas}{}^i{}_j e_\bullet^j
=\overline\psi_\bullet\Gamma^i\psi_\bullet,
 \qquad
 (\dd r_\bullet)_{\psi_\bullet}
 =2\overline\psi_\bullet\Gamma_9^\bullet\chi_\bullet.
\end{align}
\end{lemma}
\begin{proof}
The proofs of  \eqref{fExpansion} and \eqref{ReducedTorsionAndRadius} follow by the same
reduction mechanism as the torsion lemma of \cite{GS-IIA}. Explicitly, we first expand the metric connection as
$\omega^{ab}=\omega_{\bas}^{ab}+\widetilde\omega^{ab}\theta$, and suppress the label $\bullet$ except on the vertical gamma matrix.
Separating the horizontal part and the coefficient of $\theta$
placed on the left in the total space torsion condition \eqref{TorsionConstraint} gives
\begin{align*}
 \dd e^i+\omega_{\bas}{}^i{}_j e^j
   &=\overline\psi\Gamma^i\psi, &
 r\,\omega_{\bas}{}^i{}_9
   &=\widetilde\omega^i{}_j e^j+2\overline\psi\Gamma^i\chi,\\
 rf&=\overline\psi\Gamma_9^\bullet\psi
       -\omega_{\bas}{}^9{}_i e^i, &
 \dd r&=\widetilde\omega^9{}_i e^i
       +2\overline\psi\Gamma_9^\bullet\chi.
\end{align*}
The first and fourth identities yield
\eqref{ReducedTorsionAndRadius}.
Moreover,
$\omega_{\bas}{}^9{}_i=-\omega_{\bas,i9}$, since the circle is
spacelike, and so taking the $\psi$ component of the second identity and
substituting it into the third gives the mixed coefficient
$2\overline\psi\Gamma_i\chi/r^2$ of $f$, while its two-fermionic
coefficient is $\overline\psi\Gamma_9^\bullet\psi/r$.
The remaining purely even coefficient is, by definition,
$\tfrac12f_{ij}e^{ij}$.

For the flux components calculation, we note first  the bilinear forms
$(u,v)\mapsto\overline u\Gamma_a^\bullet\Gamma_{\ten}v$
on the underlying real spinorial vector space are symmetric in both theories, by \cite[Eqs. (215)-(223)]{GSS-T}.
Indeed, these operators are $\Gamma_{a\ten}$ on the A side
and also for the transverse B directions, while for its fiber direction
$\Gamma_9^B\Gamma_{\ten}=\Gamma_9$.
Since $\chi$ has odd coefficients, it follows that
$\overline\chi\Gamma_a^\bullet\Gamma_{\ten}\chi=0$, and so expanding $\Psi = \psi + \chi \theta$ in the following pairings give 
\begin{align*}
 \overline\Psi\,\Gamma_a^\bullet\Gamma_{\ten}\Psi
 &\,=\,\overline\psi\,\Gamma_a^\bullet\Gamma_{\ten}\psi
       -2\theta\,\overline\psi \,
                    \Gamma_a^\bullet\Gamma_{\ten}\chi\,,\\
 \overline\Psi\,\tG_{ab}\lambda
 &\,=\,\overline\psi\,\tG_{ab}\lambda
       +\theta\,\overline\chi\tG_{ab}\lambda\,.
\end{align*}
Next, we substitute these identities and $E^9=r\theta$ into 3-form super-flux
\eqref{HExpansion}. Collecting the purely horizontal terms yields \eqref{hExpansion}, while 
the coefficients of $\theta$ placed on the left are, respectively,
\[
 \frac r2(H_3)_{9ij}e^{ij},\qquad
 (\overline\chi\Gamma_{ij}\lambda)e^{ij}
   +2r\big(\,\overline\psi\tG_{i9}\lambda\big)e^i,\qquad
 -2\Phi\big(\,\overline\psi\Gamma_i\Gamma_{\ten}\chi\big)e^i
   +r\Phi\overline\psi\Gamma_9^\bullet\Gamma_{\ten}\psi\,.
\]
Their sum is precisely \eqref{kExpansion}, since
$H_3=h+\theta k$ and $\iota_K\theta=1$.
This also displays the origin of each factor of two
and each contraction sign.
\end{proof}

\subsection{Derivation of the super-geometrical T-duality equations}
We now examine the conditions imposed on the fields when the two super-spacetimes hosting them are in super-geometric T-duality correspondence (Def. \ref{SuperGeometricCorrespondence}). That is, we study successively the relations among the fields necessary (and sufficient) imposed by either (equivalent) conditions from Lem. \ref{NSCorrespondence} using the reduced coframe expansions of the super NS 3-fluxes from Lem. \ref{ReducedExpansions}. We do this via a series of  propositions.

\subsection*{Cubic fermionic components and the odd distribution}

\begin{proposition}[\bf Horizontal NS matching identifies
the odd distributions]
\label{HorizontalMatchingForcesCompatibility}
Under Ass.~\ref{GeometricData} and the flux prescription
of Def.~\ref{PrescribedFluxes}, the three-fermionic-leg component,
expressed in the A-side basic super-coframe, of the horizontal
matching relation $h_B=h_A$ in \eqref{BasicMatching}
forces $U=0$ in \eqref{UnrestrictedComparison}.

Consequently, the basic coframe comparison takes the form
\begin{align}\label{GeneralComparison}
 e_B^i=M^i{}_j e_A^j,
 \qquad
 \psi_B=S\psi_A+V_i e_A^i,
\end{align}
and hence
\[
 \ker e_A=\ker e_B.
\]
\end{proposition}
\begin{proof}
We use the horizontal flux expansions \eqref{hExpansion}
from Lem.~\ref{ReducedExpansions}, whose derivation applies
to each side separately and does not assume compatibility
of the two basic even coframes.
The argument is local. Invertibility of the super-coframe
comparison \eqref{UnrestrictedComparison} implies that
the bodies of $M$ and $S$ are invertible, hence these
even matrices are locally invertible.

\smallskip 
\noindent \underline{\textit{The three-fermionic-leg component.}}
The $\psi_A^3$-component of $h_B-h_A=0$ is obtained by
setting $e_A=0$ in the coframe algebra. Equivalently,
we restrict the three-form to $\mathcal{D}_A=\ker e_A$, which is an
algebraic restriction and does not require integrability
of that distribution. In more detail under this restriction, we have
$$
e^i_B \, =\,  U^i{}_{\alpha} \psi_A^{\alpha}, \qquad \psi_B \, =\,  S \psi_A
$$
with $S$ invertible, and in particular $h_A$ vanishes identically
$$
h_A|_{\mathcal{D}_A} \, = 0 
$$
so that the condition $h_B- h_A =0$ implies that  
$$
h_B|_{\mathcal{D}_A} \, = 0 \, \, .
$$

For the following calculation, we denote 
\[
 z:=S\psi_A,\qquad u:=US^{-1}\,,
\]
so that after this restriction, we have
\[
 \psi_B\,=\,z,\qquad
 e_B^i\,=\,u^i{}_\alpha z^\alpha,\qquad
 h_A\,=\,0\,.
\]
Thus the assumed three-fermionic-leg matching is
\begin{align}\label{AppendixCubicEquation}
 0 \, =h_B|_{\mathcal{D}_A}\,={}&
 \Phi_B(\overline z\Gamma_i\Gamma_{\ten}z)
       (u^i{}_\alpha z^\alpha)
 +(\overline z\Gamma_{ij}\lambda_B)
       (u^i{}_\alpha z^\alpha)
       (u^j{}_\beta z^\beta)
 +\frac1{3!}(H_3^B)_{ijk}
       (u^i{}_\alpha z^\alpha)
       (u^j{}_\beta z^\beta)
       (u^k{}_\gamma z^\gamma)\,.
\end{align}
The components $z^\alpha$ commute with one another,
while the entries of $u$ are odd superfunctions.
Products are ordered according to our degree/parity
conventions. Hence we are after showing that all entries of $u$ vanish, which will imply that $U= u S =0$.

\smallskip 
\noindent
\underline{\textit{Injectivity of the term linear in $u$.}}
We first consider an ordinary real-linear map, independently
of the odd superfunction coefficients of $u$.
Let $\Sigma$ denote the underlying real $32$-dimensional
spinor vector space, and regard $z^\alpha$ as formal commuting
variables. For an arbitrary real matrix
$a\in\operatorname{Hom}_{\FR}(\Sigma,\FR^{1,8})$, define
\begin{align}\label{AppendixLinearCubicMap}
 L\colon
 \operatorname{Hom}_{\FR}(\Sigma,\FR^{1,8})
 &\longrightarrow \operatorname{Sym}^3(\Sigma^*),
 \nonumber\\
 a&\longmapsto
 L(a)(z):=
 \sum_i(\overline z\Gamma_i\Gamma_{\ten}z)
       (a^i{}_\alpha z^\alpha)\,.
\end{align}
We show that $L$ is injective, where injectivity here translates to
\[
L(a)\, =\, 0\quad\text{as a polynomial}
\quad\Longrightarrow\quad a=0\,, 
\]
as a cubic polynomial in all the variables $z^\alpha$.

Decompose $z$ with respect to the eigenspaces of
$\Gamma_{\ten}$:
\[
 z\,=\,x+y,\qquad
 \Gamma_{\ten}x\,=\,x,\qquad
 \Gamma_{\ten}y\,=\,-y\,.
\]
The decomposed vectorial spinor pairing
\cite[Lem.~3.1]{GSS-T} gives
\[
 \overline z\Gamma_i\Gamma_{\ten}z
 \,=\,\overline x\Gamma_i x-\overline y\Gamma_i y\,.
\]
On either sixteen-dimensional sector $\Sigma_\pm$, the standard
nonzero $\Spin(1,8)$-equivariant vectorial spinor pairing induces
a map
\[
 \FR^{1,8}\longrightarrow\operatorname{Sym}^2(\Sigma_\pm^*),
 \qquad
 c\longmapsto
 \big((v,w)\mapsto\overline v\,c^i\Gamma_iw\big).
\]
Since the transverse vector representation is irreducible,
this map is injective. Hence the nine quadratic forms
$\overline x\Gamma_i x$, respectively $\overline y\Gamma_i y$,
are linearly independent.

Suppose now that $L(a)=0$. Its components of degrees
$(2,1)$ and $(1,2)$ in $(x,y)$ are, respectively,
\[
 \sum_i(\overline x\Gamma_i x)(a^i{}_\alpha y^\alpha),
 \qquad
 -\sum_i(\overline y\Gamma_i y)(a^i{}_\alpha x^\alpha)\,.
\]
By the linear independence just established, their
vanishing implies
\[
 a^i{}_\alpha y^\alpha\,=\,0,\qquad
 a^i{}_\alpha x^\alpha\,=\,0
\]
for every $i$. Hence $a$ vanishes on both eigenspaces,
so $a=0$, thus proving the injectivity of $L$.\footnote{For this argument
only the mixed cubic components are needed -- the possible
relations among the pure $x^3$ or $y^3$ components
do not enter.}

Since $L$ is an injective map between finite-dimensional
real vector spaces, it admits a real-linear left inverse.
Extending both maps by scalars therefore gives a left
inverse for
\[
 L_{\mathcal A}:=\mathrm{id}_{\mathcal A}\otimes L
\]
over the local superfunction algebra $\mathcal A$, and
likewise over any quotient of $\mathcal A$.
We may consequently apply this injectivity statement
to the actual matrix $u$, whose entries are odd
superfunctions. The real matrix $a$ above was used only
to establish this coefficientwise linear-algebraic fact.

\smallskip 
\noindent
\underline{\textit{Elimination of the odd mixing coefficients.}}
Let $I$ be the ideal generated by the \textit{finitely many}
odd entries $\{u^i{}_\alpha\}$ of $u$ in the local coefficient superalgebra.
The second and third terms of
\eqref{AppendixCubicEquation} have coefficients in
$I^2$ and $I^3$, respectively so that modulo $I^2$, that
equation therefore gives
\[
 \Phi_B(\overline z\Gamma_i\Gamma_{\ten}z)
       (u^i{}_\alpha z^\alpha)
 \,=\,0\pmod{I^2}\,.
\]
Since $\Phi_B$ has positive body, it is invertible.
Applying the left inverse of
\eqref{AppendixLinearCubicMap} over the quotient
superalgebra now with coefficients in \(\mathcal A/I^2\) shows that every entry of $u$ belongs
to $I^2$. Since by construction of an ideal we also have $I^2\subset I$, we have $I=I^2$.

Now an ideal generated by, say, $m$ odd elements satisfies
$I^{m+1}=0$: after reordering, every product of
$m+1$ generators contains a repeated odd generator,
whose square vanishes.
Iterating $I=I^2$ sufficiently many times therefore gives $$
I\,=\, I^{m+1} \,= \,0
$$
Hence $u=0$ and consequently 
$$
U\, =\, uS\, =\,0\, .
$$
The comparison thus reduces to
\[
 e_B^i\,=\,M^i{}_j e_A^j\,,
\]
and invertibility of $M$ yields
$\ker e_A=\ker e_B$.

The term $V_i e_A^i$ disappears under the initial
restriction, so this argument imposes no vanishing
condition on $V$.
\end{proof}

\begin{remark}[\bf Compatibility of the reduced odd distributions]
The basic even coframes determine rank-$(0|32)$ distributions
\[
 \mathcal D_A:=\ker e_A,
 \qquad
 \mathcal D_B:=\ker e_B.
\]
Under the matching hypothesis of
Prop.~\ref{HorizontalMatchingForcesCompatibility},
these distributions coincide:
\[
 \mathcal D_A=\mathcal D_B=:\mathcal D.
\]
Equivalently, the basic even coframes span the same
cotangent submodule.
The fermionic coframes may still differ by $
 \psi_B=S\psi_A+V_i e_A^i $
but nevertheless on $\mathcal{D}$ we have
$$
 \psi_B|_{\mathcal D}=S\,\psi_A|_{\mathcal D}\, .
$$

Now, the reduced bosonic supertorsion constraints are
\[
 \dd e_\bullet^i+\omega_\bullet{}^i{}_j\wedge e_\bullet^j
 =\overline\psi_\bullet\Gamma^i\psi_\bullet,
 \qquad \bullet=A,B\, , 
\]
and so for ``odd''  $X,Y\in\Gamma(\mathcal D)$, the connection term vanishes upon
evaluation, since $e_\bullet(X)=e_\bullet(Y)=0$, while
\[
 (\dd e_\bullet^i)(X,Y)=-e_\bullet^i([X,Y]).
\]
Hence these constraints identify exactly the \emph{``Levi form'' (the
supercommutator modulo $\mathcal D$)}
\[
 \mathcal L(X,Y):=[X,Y]\bmod\mathcal D
\]
with the spinor bilinear through
\[
 e_\bullet^i\big(\mathcal L(X,Y)\big)
 =-\big(\overline\psi_\bullet\Gamma^i\psi_\bullet\big)(X,Y).
\]
Here $e_\bullet^i$ descends to $TN/\mathcal D$, since it annihilates
$\mathcal D$. In particular,
\[
 \left.\overline\psi_B\Gamma^i\psi_B\right|_{\mathcal D\times\mathcal D}
 =M^i{}_j
 \left.\overline\psi_A\Gamma^j\psi_A\right|_{\mathcal D\times\mathcal D}\, ,
\]
and the two bilinear expressions present a single intrinsic
supersymmetry bracket in different coframes (cf. 
\cite[Introduction, Eq.~(2)]{FigueroaOFarrillSanti}).

Thus horizontal NS matching forces the two reduced superspace
geometries to share their odd distribution. Together with the bosonic supertorsion constraints, this
identifies the spinor bilinears on the two sides as
coframe expressions of the same intrinsic Levi form. Equality of the
complementary even distributions $\ker\psi_A$ and $\ker\psi_B$
is not required, with their difference encoded by the allowed
term $V_i e_A^i$.
\end{remark}

\subsection*{Quadratic fermionic components and the even coframe}
\begin{proposition}[\bf Relative scale and the transverse Lorentz frame]
\label{QuadraticMatching}
Under Ass.~\ref{GeometricData} and
Def.~\ref{PrescribedFluxes}, assume the three-fermionic-leg
component of $h_B=h_A$ in \eqref{BasicMatching}.
Then the two-fermionic-leg components of
\eqref{BasicMatching} have the following consequences.
\begin{enumerate}[leftmargin=.8cm,topsep=3pt,itemsep=4pt]
\item[\bf (i)]
Before aligning the coframes, their comparison is locally
\[
 e_B^i\,=\,s\Lambda^i{}_j e_A^j\,,
\]
where
\[
 s\,=\,r_A r_B\Phi_A\,=\,\sqrt{\Phi_A/\Phi_B}
\]
is an even superfunction with positive body, determined by
the supplied fields, and $\Lambda\in SO(1,8)$ admits a
compatible local $\Spin(1,8)$ lift $L$.
For the appropriate choice of reduced spinor identification specified
in the proof, the corresponding fermionic comparison
matrix is
\[
 S\,=\,\sqrt{s}\,L\,.
\]

\item[\bf (ii)]
Upon choosing a $\Spin(1,8)$ gauge transformation to align
the coframes,\footnote{Keeping the B-side frame fixed,
transform $e_A\mapsto\Lambda e_A$ and $\psi_A\mapsto L\psi_A$,
with the remaining fields transformed accordingly.
This leaves $E_A^9$ fixed and gives $e_B=se_A$ and
$S=\sqrt{s}\,\mathrm{id}$ in the transformed frames,
for which we retain the same notation.} the comparison takes the form
\begin{align}\label{ScaleRules}
 e_B^i\,=\,s\,e_A^i,\qquad
 S\,=\,\sqrt{s}\,\mathrm{id}\, ,
\end{align}
with $s=r_A r_B \Phi_A = \sqrt{\Phi_A/\Phi_B}$ as above.
\end{enumerate}
Conversely, \eqref{ScaleRules} gives all the fermion-quadratic
matching components.
\end{proposition}
\begin{proof}
By Prop.~\ref{HorizontalMatchingForcesCompatibility},
the assumed three-fermionic-leg matching forces $U=0$.
We may therefore use the triangular comparison
\eqref{GeneralComparison}.

Let $\overline S$ denote the adjoint of $S$ from  $\psi_B=S\psi_A+V_i e_A^i$, with respect
to the inherited spinor pairing, characterized by
\[
 \big(\,\overline{Su}\,v\big)\,=\,\big(\overline u\,\overline S v\big)\,.
\]

\smallskip 
\noindent
\underline{\textit{The relative scale.}} Using the comparison \eqref{GeneralComparison}, the
$\psi_A^2$-components of $f_B=k_A$ and $k_B=f_A$ are,
respectively,
\begin{align*}
 \frac1{r_B}\overline\psi_A\overline S\Gamma_9^B S\psi_A
 &\,=\,r_A\Phi_A
       \overline\psi_A\Gamma_9\Gamma_{\ten}\psi_A\,,\\
 r_B\Phi_B\overline\psi_A\overline S
       \Gamma_9^B\Gamma_{\ten}S\psi_A
 &\,=\,\frac1{r_A}\overline\psi_A\Gamma_9\psi_A\,.
\end{align*}
Since $\Gamma_9\Gamma_{\ten}=\Gamma_9^B$ and
$\Gamma_9^B\Gamma_{\ten}=\Gamma_9$, comparison of the
symmetric spinor coefficients gives
\begin{align}\label{QuadraticCongruences}
 \overline S\Gamma_9^B S\,=\,a\Gamma_9^B\, ,\qquad
 \overline S\Gamma_9S\,=\,b\Gamma_9\,,
\end{align}
where $a:=r_A r_B\Phi_A$ and $
 b:=(r_A r_B\Phi_B)^{-1}.$
Multiplying the first matrix identity on the left by
the inverse of the second gives
\[
 \big(\,\overline S\Gamma_9S\big)^{-1}
 \big(\,\overline S\Gamma_9^B S\big)
 \,=\,(b\Gamma_9)^{-1}\big(a\Gamma_9^B\big),
\]
hence
\[S^{-1}\Gamma_{\ten}S\,=\,\frac ab\,\Gamma_{\ten}\,.
\]
Squaring and using $\Gamma_{\ten}^2=\mathrm{id}$ yields
$(a/b)^2=1$, and
since $a/b$ has positive body and so invertible, $a/b+1$ is also invertible. Thus
$(a/b-1)(a/b+1)=0$ implies $a/b-1=0$, i.e.,
$$
a=b\, ,
$$
including over
superfunctions. Expanding out this says that
\begin{align*}
s\,:= a\,=\,b\,&=\,r_A r_B\Phi_A
=\, (r_B r_A \Phi_B)^{-1} 
\end{align*}
and also since $ab= s^2= \Phi_A/\Phi_B$, 
$$
s \, = \, \sqrt{\Phi_A/\Phi_B}\, . 
$$
Lastly, since $a/b=1$, we also deduce that $S$ commutes with $\Gamma_{10}$
\[
S\Gamma_{\ten}\,=\,\Gamma_{\ten}S\,.
\]

\smallskip 
\noindent
\underline{\textit{The Lorentz transformation.}} Similarly, the $\psi_A^2e_A$ component of $h_B=h_A$ is
\[
 \Phi_B
 \big(\,\overline\psi_A\overline S
      \Gamma_i\Gamma_{\ten}S\psi_A\big)M^i{}_j e_A^j
 \,=\,
 \Phi_A
 \big(\,\overline\psi_A\Gamma_j\Gamma_{\ten}\psi_A\big)e_A^j\,.
\]
Comparing coefficients, using that $S$ commutes with
$\Gamma_{\ten}$ as we derived, and canceling $\Gamma_{\ten}$ on
the right gives
\[
 \overline S\Gamma_iS\,M^i{}_j
 \,=\,\frac{\Phi_A}{\Phi_B}\Gamma_j
 \,=\,s^2\Gamma_j\,.
\]
Using $\overline{S}\Gamma_9S=b\Gamma_9$ from \eqref{QuadraticCongruences} and $\Gamma_9^{-1}=\Gamma_9$,
we obtain
\begin{align}\label{ConjugationIdentity}
 S^{-1}\Gamma_9\Gamma_iS
 \,=\,(\overline S\Gamma_9S)^{-1}
       (\overline S\Gamma_iS)
 \,=\,s\,\Gamma_9\Gamma_j(M^{-1})^j{}_i\, . 
\end{align}
Now for $i,j=0,\ldots,8$, the Clifford relations give
\begin{align}\label{Gamma9GammaiCliffordRelations}
 \{\Gamma_9\Gamma_i,\Gamma_9\Gamma_j\}
 \,=\,-\{\Gamma_i,\Gamma_j\}
 \,=\,-2\eta_{ij}\,\mathrm{id}\,,
\end{align}
and since conjugation preserves anticommutators, $\big\{S^{-1}A S,\,
       S^{-1}BS\big\}
=S^{-1}\{A,B\} S, 
$ it follows from \eqref{ConjugationIdentity} that
\[
 \eta_{ij}
 \,=\,s^2\eta_{kl}(M^{-1})^k{}_i(M^{-1})^l{}_j.
 \]
Equivalently, this says that
$$
M^T\eta M\,=\,s^2\eta\,, 
$$
hence $M=s\Lambda$, where
$\Lambda:=s^{-1}M$ satisfies $\Lambda^T\eta\Lambda=\eta$, i.e.,
$$
M\, = \, s \Lambda, \qquad \Lambda \in \mathrm{O}(1,8)\, .
$$

It remains to show that $\Lambda$ preserves orientation. Substituting $M=s\Lambda$ into the conjugation identity \eqref{ConjugationIdentity} gives
\[
 S^{-1}(\Gamma_9\Gamma_i)S
 \,=\,(\Gamma_9\Gamma_j)(\Lambda^{-1})^j{}_i\,.
\]
In our inherited eleven-dimensional Clifford conventions,
$\Gamma_0\Gamma_1\cdots\Gamma_9\Gamma_{\ten}=\mathrm{id}$.
Hence the Clifford volume element
\[
 \Omega
 \,:=\,(\Gamma_9\Gamma_0)(\Gamma_9\Gamma_1)\cdots
       (\Gamma_9\Gamma_8)
 \,=\,-\Gamma_0\Gamma_1\cdots\Gamma_9
 \,=\,-\Gamma_{\ten}
\]
is fixed by conjugation with $S$ 
$$
S^{-1}\Omega S=\Omega\, ,
$$ since $S$ commutes
with $\Gamma_{\ten}$.
On the other hand, orthogonality of $\Lambda$ implies that
the transformed generators in the expanded expression
\[
\begin{aligned}
S^{-1}\Omega S
&=\bigl[S^{-1}(\Gamma_9\Gamma_0)S\bigr]\cdots
  \bigl[S^{-1}(\Gamma_9\Gamma_8)S\bigr]\\
&=\prod_{i=0}^{8}
 \left[(\Gamma_9\Gamma_j)(\Lambda^{-1})^j{}_i\right],
\end{aligned}
\]
mutually anticommute for distinct
indices. Their product is therefore fully antisymmetrized
and transforms by the determinant of $\Lambda^{-1}$
\[
 S^{-1}\Omega S
 \,=\,\det(\Lambda^{-1})\,\Omega\,.
\]
That is, $\Omega= \det(\Lambda^{-1}) \Omega$, and invertibility of $\Omega= -\Gamma^{10}$ gives $\det\Lambda=1$,
hence 
$$\Lambda\quad \in \quad  SO(1,8)\, . $$
Note this argument holds over even superfunctions, including
their nilpotent parts.

\smallskip 
\noindent
{\underline{\textit{The Spin transformation}}.}  Choose locally an even transverse Clifford lift $L$ of
$\Lambda$, so that the standard Clifford conjugation action
\cite[\S1.3 and Thm.~1.13]{Gallier} gives\footnote{On the body,
\(
 L=(v_1^i\Gamma_i)\cdots(v_{2k}^i\Gamma_i), \quad 
 \eta_{ij}v_a^i v_a^j\in\{1,-1\},
\)
corresponding to a decomposition of $\Lambda$ into
reflections in non-null directions. The two lifts of
the same Lorentz transformation differ by the overall
sign $L\mapsto-L$.}
\[
 L^{-1}\Gamma_iL
 \,=\,\Gamma_j(\Lambda^{-1})^j{}_i\,.
\]
On the body, such a lift exists because every
(orientation-preserving) Lorentz transformation is a composition
of an even number of reflections in non-null directions, and locally extends to the ambient supermanifold.%
\footnote{The lift extends locally to superfunction-valued
$\Lambda$ because the Clifford covering is a local
diffeomorphism. After restricting the base neighbourhood,
compose $\Lambda$ with an inverse branch of the covering
defined near its body image.}
Taking the corresponding Clifford vectors to have squared
norm $\pm1$ gives
\[
 \overline L L\,=\,\varepsilon\,\mathrm{id},
 \qquad \varepsilon\in\{1,-1\}\,.
\]
Since $L$ lies in the even Clifford algebra generated by
$\Gamma_0,\ldots,\Gamma_8$, it commutes with both
$\Gamma_9$ and $\Gamma_{\ten}$. Hence L also satisfies the same relation as in S does \eqref{ConjugationIdentity}
\begin{align}\label{LConjugationIdentity}
 L^{-1}(\Gamma_9\Gamma_i)L
 \,=\, \Gamma_9 L^{-1} \Gamma_iL \, = \, (\Gamma_9\Gamma_j)(\Lambda^{-1})^j{}_i\,.
\end{align}
We will show that the matching conditions force
$\varepsilon=1$, equivalently that it preserves the pairing
\[
\overline{Lu}\,Lv
=\overline u\,\overline L L\,v
=\varepsilon\,\overline u\,v.
\]
for all spinors $u,v$. This is the normalization required for the desired
factorization $S=\sqrt{s}\,L$ to satisfy the derived relation
$\overline S\Gamma_9S=s\Gamma_9$ from \eqref{QuadraticCongruences}: since $L$ commutes
with $\Gamma_9$, that factorization would give
$\overline S\Gamma_9S=s\varepsilon\Gamma_9$.

By construction $L$ satisfies same conjugation relation \eqref{LConjugationIdentity} on
the products $\Gamma_9\Gamma_i$ as that of $S$ from \eqref{ConjugationIdentity}. Consequently, $L^{-1}S$
commutes with all these products 
\(\Gamma_9\Gamma_i\)
\[
\begin{aligned}
(L^{-1}S)^{-1}(\Gamma_9\Gamma_i)(L^{-1}S)
&=S^{-1}L(\Gamma_9\Gamma_i)L^{-1}S\\
&=S^{-1}(\Gamma_9\Gamma_j)S\,\Lambda^j{}_i\\
&=(\Gamma_9\Gamma_k)(\Lambda^{-1})^k{}_j
  \Lambda^j{}_i\\
&=\Gamma_9\Gamma_i.
\end{aligned}
\]
and also with $\Gamma_{\ten}$ (since each of $S$ and $L$ separately do).
On each of the two sixteen-dimensional eigenspaces of
$\Gamma_{\ten}$, the eight products $\Gamma_9\Gamma_i$,
for $i=1,\ldots,8$, generate the corresponding Clifford algebra by \eqref{Gamma9GammaiCliffordRelations}, and hence the full real matrix algebra,
since \cite[Thm.~1.17]{Gallier} \footnote{Its representation on either sixteen-dimensional sector
is unital and hence faithful, since this matrix algebra
is simple. Equality of dimensions then identifies its
image with the full endomorphism algebra.}
\[
\mathrm{Cl}(0,8)\, \cong\, \operatorname{Mat}_{16}(\mathbb R) \, ,
\]
Since the commutant of the latter is scalars, the map $L^{-1}S$ restricted to either 16-dimensional sector is thus a scalar, i.e.,
\[
 L^{-1}S\,=\,d_+P_++d_-P_-\,,
 \qquad
 P_\pm\, :=\, \tfrac12(\mathrm{id}\pm\Gamma_{\ten})\,,
\]
where $d_\pm$ are \textit{invertible} even superfunctions and $P_\pm$ are the projectors to each eigenspace.

Now, since $L$ commutes with $\Gamma_9$, we have
$\overline L\Gamma_9L=\varepsilon\Gamma_9$.
Moreover, skew-adjointness of $\Gamma_{\ten}$ and its
anticommutation with $\Gamma_9$ give \cite[Eq. (117)]{GSS-T}
\[
\overline{P_\pm}\,=\,P_\mp,
 \qquad
 P_\mp\Gamma_9\,=\,\Gamma_9P_\pm\,.
\]
After a small calculation upon substituting \(
S=L(d_+P_++d_-P_-)
\) in the congruence
$\overline S\Gamma_9S=s\Gamma_9$ from \eqref{QuadraticCongruences}, the latter becomes
\[
 \varepsilon\Gamma_9
 \big(d_+^2P_++d_-^2P_-\big)
 \,=\,s\Gamma_9,
\]
where by multiplying on the left by $\Gamma_9$ itself, we get $\varepsilon (d_+^2P_++d_-^2P_-) = s\, \mathrm{id} $. Hence restricting to each eigenspace yields
$$ \varepsilon d_+^2\,=\,\varepsilon d_-^2\,=\,s\,.
$$
The positive body of $s$ and the nonzero real bodies
of $d_\pm$ force $\varepsilon=1$ and so $d_+^2=d_-^2=s
$. 
It follows that
\[
 d_\pm\,=\,\epsilon_\pm\sqrt{s},
 \qquad \epsilon_\pm\in\{1,-1\},
\]
locally also over superfunctions: in
$(d_\pm-\sqrt{s})(d_\pm+\sqrt{s})=0$,
one factor has nonzero body and is therefore invertible.
Consequently,
\[
 S\,=\,\sqrt{s}\,L
       \big(\epsilon_+P_++\epsilon_-P_-\big)\,.
\]
In particular, $L$ preserves the inherited spinor pairing
and gives the required compatible local Spin lift.

\smallskip 
\noindent
\underline{\textit{The residual signs and frame alignment.}} The signs $\epsilon_\pm$ are the residual signs of the
two spinor sectors. Absorbing $\epsilon_+$ into the choice
of lift $L$ and setting $\delta:=\epsilon_+\epsilon_-$ gives
\[
 S\,=\,\sqrt{s}\,L(P_++\delta P_-),
 \qquad \delta\in\{1,-1\}\,.
\]
Since $\overline S S=s\delta\,\mathrm{id}$, the relative
sign $\delta$ is globally defined and locally constant.
Moreover, the projectors $P_\pm$ commute with the reduced
Spin transition functions. Thus, under the supplied global
bundle identification, the expression
\[
 L\,=\,s^{-1/2}S(P_++\delta P_-)
\]
shows that the local lifts patch compatibly with the
background Spin bundle.

Notice, the relative sign $\delta$ cannot be removed simply by changing
the sign of the Spin lift. Nevertheless, allowing an additional
relative-sign choice in the identification of the reduced
spinor representations,\footnote{This is a choice in the
$\Spin(1,8)$-equivariant identification
$(u_+,u_-)\mapsto(u_+,\Gamma_9u_-)$, which may instead
be chosen as
$(u_+,u_-)\mapsto(u_+,\delta\,\Gamma_9u_-)$.
Since $\delta$ is locally constant, this choice is compatible
with the reduced Spin transition functions.
It is separate from the principal Spin-bundle identification
and is not a Spin gauge transformation.
The pairing and dual-spinor conventions must be transported
consistently under this change. If the original spinor
identification and pairing conventions are held fixed,
the factor $P_++\delta P_-$ must instead be retained.}
we may absorb $\delta$ into that identification and write
$$
S=\sqrt{s}\,L \, .
$$
With this additional convention, the relative Spin gauge
transformation
$e_A\mapsto\Lambda e_A$, $\psi_A\mapsto L\psi_A$
gives
\[
 e_B\,=\,s e_A,\qquad S\,=\,\sqrt{s}\,\mathrm{id}
\]
in the aligned frames, retaining the same notation
for the transformed fields.

The scalar relations
$\Phi_B=\Phi_A/s^2$ and $r_B=s/(r_A\Phi_A)$
follow from $a=b=s$.
In this convention, direct substitution into the quadratic
components of $f_B=k_A$, $k_B=f_A$ and $h_B=h_A$
proves the converse.
\end{proof}

\subsection*{Linear fermionic components and the odd coframe}
\begin{proposition}[\bf Fermionic coframe, dilatino and winding-spinor rules]\label{FermionicMatching}
In the aligned frames of Prop.~\ref{QuadraticMatching}, define the
odd spinor superfunction $\kappa$ by
\begin{align}\label{KappaDefinition}
 2\overline\psi_A\kappa=(\dd\log s)_{\psi_A}
 =\big(\dd\log(r_A r_B\Phi_A)\big)_{\psi_A}.
\end{align}
Under the torsion constraints, the one-fermion components of
\eqref{BasicMatching} are equivalent to
\begin{align}
 \psi_B&=\sqrt{s}\big(\psi_A+\Gamma_i\kappa\,e_A^i\big),
 \label{BasicFermionRule}\\
 \lambda_B&=s^{-5/2}\big(\lambda_A-2\Phi_A\Gamma_{\ten}\kappa\big),
 \label{DilatinoRule}\\
 \chi_B&=\sqrt{s}\left(
 -\frac{\Gamma_{\ten}\chi_A}{r_A^2\Phi_A}
 +\frac{\Gamma_9\lambda_A}{r_A\Phi_A^2}
 -\frac{\Gamma_9^B\kappa}{r_A\Phi_A}\right).
 \label{WindingSpinorRule}
\end{align}
Together with \eqref{ScaleRules}, these imply every component of
\eqref{BasicMatching} containing at least one $\psi_A$ factor.
\end{proposition}
\begin{proof}
We look at the shifts one at a time. 

\smallskip 
\noindent \underline{\textit{The gravitino shift.}}
By our preceding results in aligned frames,  \(
e_B^i=s\,e_A^i \) and $
\psi_B=\sqrt{s}\,\psi_A+V_i e_A^i =\sqrt{s}(\psi_A+\nu_i e_A^i)$ where $\nu_i = V_i/ \sqrt s$.
Substituting into the $B$-horizontal torsion constraint
\eqref{ReducedTorsionAndRadius}
\[
\dd e_B^i+\omega_B{}^i{}_j e_B^j
\, = \, \overline\psi_B\Gamma^i\psi_B.
\]
and dividing by $s$ we get 
$$
(\dd \log s) e_A^i + \dd e_A^i +  \omega_{B}{}
^i{}_j e^j_A \, = \, \overline{(\psi_A+\nu_k e_A^k)}
\,
\Gamma^i(\psi_A+\nu_\ell e_A^\ell)
\ ,
$$
where $\dd \log s = \frac{\dd s}{s}$. Subtracting from this the $A$-horizontal torsion constraint
\[
\begin{aligned}
(\dd\log s)e_A^i
+(\omega_B{}^i{}_j-\omega_A{}^i{}_j)e_A^j
\,=\,{}&
\overline{(\psi_A+\nu_k e_A^k)}
\,
\Gamma^i(\psi_A+\nu_\ell e_A^\ell)
-\overline\psi_A\Gamma^i\psi_A\, ,
\end{aligned}
\]
whose $\psi_A e_A$ component is

\[
(\dd\log s)_{\psi_A}\,e_{A,i}
+(\omega_{B,ij}-\omega_{A,ij})_{\psi_A}e_A^j
\, = \, 
2\big(\,\overline\psi_A\Gamma_i\nu_j\big)e_A^j.
\]
Writing now $ 2\overline\psi_A\kappa=(\dd\log s)_{\psi_A}$ 
and taking the symmetric part in the two vector
indices $(i,j)$ reads
\[
 \Gamma_i\nu_j+\Gamma_j\nu_i=2\eta_{ij}\kappa\ , ,
\]
since the connections are both Lorentz, and hence antisymmetric in lowered indices.
Setting $j=i$ with no summation and multiplying by $\Gamma_i^{-1}$
gives 
$$
\nu_i=\Gamma_i\kappa \, ,
$$ 
which verifies \eqref{BasicFermionRule}.
The antisymmetric part specifies the
odd component of the connection difference.

\smallskip 
\noindent
\underline{\textit{The dilatino shift.}} Substitute this shift $\psi_B=\sqrt{s}\big(\psi_A+\Gamma_i\kappa\,e_A^i\big)$,  $e_B^i=s e_A^i$, and
$\Phi_B=s^{-2}\Phi_A$ into the horizontal flux expansion
\eqref{hExpansion}, and compare the $\psi_A e_A^2$
components of $h_B=h_A$.
The B-side dilatino term contributes
\[
 s^{5/2}
 \big(\,\overline\psi_A\Gamma_{ij}\lambda_B\big)e_A^{ij},
\]
where the factor $s^{5/2}$ comes from the fermionic
coframe and the two even coframes.
The quadratic fermionic term contributes its two cross
terms, whose overall scale is $\Phi_B s^2=\Phi_A$.
Together these give
\begin{align*}
 2\Phi_A
 \big(\,\overline\psi_A\Gamma_i\Gamma_{\ten}\Gamma_j\kappa\big)
 e_A^j e_A^i
 =2\Phi_A
 \big(\,\overline\psi_A\Gamma_{ij}\Gamma_{\ten}\kappa\big)
 e_A^{ij}.
\end{align*}
Here we used the anticommutation of $\Gamma_{\ten}$
with $\Gamma_j$ and the antisymmetry of $e_A^{ij}$.
All remaining B-side terms have a different
fermionic-coframe degree, while the A-side contribution
is $(\overline\psi_A\Gamma_{ij}\lambda_A)e_A^{ij}$.
Hence the matching equation reads
\[
 \overline\psi_A\Gamma_{ij}
 \bigl(
 s^{5/2}\lambda_B
 +2\Phi_A\Gamma_{\ten}\kappa
 -\lambda_A
 \bigr)e_A^{ij}=0.
\]
Independence of the coframe monomials and nondegeneracy
of the spinor pairing imply that $\Gamma_{ij}$ annihilates
the spinor in parentheses for every $i\ne j$.
Since any fixed such $\Gamma_{ij}$ is invertible,
that spinor vanishes, giving \eqref{DilatinoRule}.

\smallskip 
\noindent
\underline{\textit{The remaining shift.}} Similarly, compare the $\psi_A e_A$ components of
$f_B=k_A$, using \eqref{fExpansion} and
\eqref{kExpansion}.
The term
$2(\overline\psi_B\Gamma_i\chi_B)e_B^i/r_B^2$
in $f_B$ contributes
\[
 \frac{2s^{3/2}}{r_B^2}
 \big(\,\overline\psi_A\Gamma_i\chi_B\big)e_A^i.
\]
The two cross terms in
$\overline\psi_B\Gamma_9^B\psi_B/r_B$
contribute
\[
 \frac{2s}{r_B}
 \big(\,\overline\psi_A\Gamma_i\Gamma_9^B\kappa\big)e_A^i,
\]
where we used the inherited spinor pairing and
$\Gamma_9^B\Gamma_i=\Gamma_i\Gamma_9^B$.
The remaining terms in $f_B$ have a different
fermionic-coframe degree, so we ignore them for this computation.
On the A-side, the required component of $k_A$ is
\[
 2r_A\big(\,\overline\psi_A\Gamma_i\Gamma_9\lambda_A\big)e_A^i
 -2\Phi_A
 \big(\,\overline\psi_A\Gamma_i\Gamma_{\ten}\chi_A\big)e_A^i.
\]
Thus the matching equation reads
\begin{align*}
 \frac{2s^{3/2}}{r_B^2}
 \big(\,\overline\psi_A\Gamma_i\chi_B\big)e_A^i
 +\frac{2s}{r_B}
 \big(\,\overline\psi_A\Gamma_i\Gamma_9^B\kappa\big)e_A^i
 =2r_A\big(\,\overline\psi_A\Gamma_i\Gamma_9\lambda_A\big)e_A^i
 -2\Phi_A
 \big(\,\overline\psi_A\Gamma_i\Gamma_{\ten}\chi_A\big)e_A^i.
\end{align*}
Independence of the coframe monomials, nondegeneracy
of the pairing, and invertibility of any fixed $\Gamma_i$
therefore give
\[
 \frac{s^{3/2}}{r_B^2}\chi_B
 +\frac{s}{r_B}\Gamma_9^B\kappa
 =
 r_A\Gamma_9\lambda_A-\Phi_A\Gamma_{\ten}\chi_A.
\]
Solving for $\chi_B$ yields
\[
 \chi_B
 =\frac{r_B^2}{s^{3/2}}
 \bigl(r_A\Gamma_9\lambda_A
       -\Phi_A\Gamma_{\ten}\chi_A\bigr)
 -\frac{r_B}{\sqrt{s}}\Gamma_9^B\kappa.
\]
Substituting $r_B=s/(r_A\Phi_A)$ gives
\eqref{WindingSpinorRule}.
Multiplying that rule by $\sqrt{s}\,\Gamma_9^B$,
and using
$\Gamma_9^B\Gamma_9=-\Gamma_{\ten}$,
$\Gamma_9^B\Gamma_{\ten}=\Gamma_9$, and
$(\Gamma_9^B)^2=-\mathrm{id}$,
also gives the equivalent form
\begin{align}\label{WindingSpinorComparison}
 \sqrt{s}\,\Gamma_9^B\chi_B
 =r_B\left(
 \kappa-\frac{\Gamma_9\chi_A}{r_A}
       -\frac{\Gamma_{\ten}\lambda_A}{\Phi_A}
 \right).
\end{align}
which we record for future reference.

For the converse, the preceding computations already verify
$h_B=h_A$ and $f_B=k_A$ in one-fermion degree. Substitution into
the remaining equality $k_B=f_A$ verifies it as well: the dilatino terms
cancel; the three coefficients of
$\overline\psi_A\Gamma_i\Gamma_9\kappa e_A^i$ are
$4/r_A,-2/r_A,-2/r_A$, and hence cancel as well.
The remainder is $2\overline\psi_A\Gamma_i\chi_A e_A^i/r_A^2$,
as in $f_A$. Together with the previously established cubic and quadratic
matching, this verifies every component containing at least
one \(\psi_A\) factor.
\end{proof}

Recalling that the total fermionic coframes are given by $
\Psi_\bullet=\psi_\bullet+\chi_\bullet\theta_\bullet$, we also note that on the correspondence superspace the resulting relation between
the \emph{total} fermionic coframes is therefore
\begin{align}\label{TotalFermionRule}
 q_B^*\Psi_B=\sqrt{s}\,q_A^*\Psi_A
 +\sqrt{s}\,\Gamma_i\kappa e_A^i
 +\chi_B\theta_B-\sqrt{s}\,\chi_A\theta_A,
\end{align}
where pullbacks on the right are suppressed. To see this, temporarily suppress all pullbacks and substitute the basic fermionic rule:
\[
\begin{aligned}
\Psi_B
&=\sqrt{s}\bigl(\psi_A+\Gamma_i\kappa e_A^i\bigr)
  +\chi_B\theta_B\\
&=\sqrt{s}\bigl(\Psi_A-\chi_A\theta_A\bigr)
  +\sqrt{s}\,\Gamma_i\kappa e_A^i
  +\chi_B\theta_B.
\end{aligned}
\]

The fermionic coframe transformation has the following rigidity consequence: a nonconstant 
relative scale necessarily induces mixing between the fermionic and even coframes.

\begin{corollary}[\bf No gravitino mixing forces constant relative scale]\label{NoMixingConstantScale}
Under the hypotheses of Prop.~\ref{FermionicMatching}, in the same
aligned frames, the fermionic transformation has no even-coframe
admixture, $\psi_B=\sqrt{s}\,\psi_A$, if and only if $\dd s=0$.
Thus $s$ is constant on each connected component of the common base.
\end{corollary}
\begin{proof}
The absence of mixing and \eqref{BasicFermionRule} give
$\Gamma_i\kappa=0$ for all $i$, hence $\kappa=0$.
By \eqref{KappaDefinition}, the $\psi_A$ component of
$\dd\log s$ vanishes. Since $s$ is basic, write
$\dd\log s=u_i e_A^i$. The two-$\psi_A$ component of
$\dd^2\log s=0$, using the horizontal
supertorsion constraint, reads
\[
  u_i\,\overline\psi_A\Gamma^i\psi_A=0.
\]
The nine quadratic forms
\(\overline\psi_A\Gamma^i\psi_A\) are linearly independent,
as in the proof of
Prop.~\ref{HorizontalMatchingForcesCompatibility}.
Hence all \(u_i\) vanish. Conversely,
$\dd s=0$ implies $\kappa=0$ by \eqref{KappaDefinition},
and then \eqref{BasicFermionRule} has no mixing term.
\end{proof}

\subsection*{The remaining purely even super-coframe equations}
\begin{proposition}[\bf Purely even coefficient matching]\label{EvenMatching}
For brevity, set $v:=\sqrt{s}\,\Gamma_i\kappa e_A^i$.
After establishing \eqref{ScaleRules}--\eqref{WindingSpinorRule}, the remaining
conditions in \eqref{BasicMatching}, namely legs only along $e_A=e_B/s$-factors, are exactly
\begin{align}
 \frac12f_{B,ij}e_B^{ij}
 ={}&\left(\frac{r_A}{2}(H_3^A)_{9ij}
             +\overline\chi_A\Gamma_{ij}\lambda_A\right)e_A^{ij}
 -\frac2{r_B^2}(\overline v\Gamma_i\chi_B)e_B^i
 -\frac1{r_B}\overline v\Gamma_9^Bv,
 \label{EvenCurvatureRule}\\
 \frac{r_B}{2}(H_3^B)_{9ij}e_B^{ij}
 ={}&\frac12f_{A,ij}e_A^{ij}
 -(\overline\chi_B\Gamma_{ij}\lambda_B)e_B^{ij}
 +2r_B(\overline v\Gamma_i\Gamma_9^B\lambda_B)e_B^i
 \notag\\
 &+2\Phi_B(\overline v\Gamma_i\Gamma_{\ten}\chi_B)e_B^i
 -r_B\Phi_B\overline v\Gamma_9v,
 \label{EvenWindingRule}\\
 \frac1{3!}(H_3^B)_{ijk}e_B^{ijk}
 ={}&\frac1{3!}(H_3^A)_{ijk}e_A^{ijk}
 -(\overline v\Gamma_{ij}\lambda_B)e_B^{ij}
 -\Phi_B(\overline v\Gamma_i\Gamma_{\ten}v)e_B^i.
 \label{EvenHorizontalRule}
\end{align}
\end{proposition}
\begin{proof}
The common projection to zero $\psi_A$ factors sends
$\psi_A\mapsto0$ and $\psi_B\mapsto v$.
Apply it to $f_B=k_A$, $k_B=f_A$, $h_B=h_A$, respectively, in the
expansions of Lem.~\ref{ReducedExpansions}. The three resulting
equations are exactly \eqref{EvenCurvatureRule}--\eqref{EvenHorizontalRule}.
All their displayed terms have only even coframe factors, since $v$
itself is linear in $e_A$. All positive-fermion components were
treated in Props.~\ref{HorizontalMatchingForcesCompatibility},
\ref{QuadraticMatching} and \ref{FermionicMatching},
so this exhausts the matching conditions. Substituting $e_B=se_A$
makes each equation a coefficient identity in the same frame.
\end{proof}

\begin{remark}[\bf Purely even components retain fermion bilinears]
The terms $\overline\chi\Gamma_{ij}\lambda$ and the $v$-dependent
terms cannot be omitted from an equivalence theorem on superspace.
They contribute to the even-coframe coefficients even when their
coefficient superfunctions are nilpotent. The relevant projection
is a coframe projection, not evaluation at zero physical fermions.
\end{remark}

\newpage 

\Needspace{10\baselineskip}
\section{The superspace T-duality theorems}

\subsection{Equivalence theorem and local Buscher rules}

The content of the previous propositions may be summarized in the following theorem.
\begin{theorem}[\bf Geometrical T-duality via superspace]\label{GeometricalTDuality}
Let two type IIA and IIB principal-circle superspacetimes be supplied
as in Ass.~\ref{GeometricData}, with closed on-shell NS super-fluxes of
Def.~\ref{PrescribedFluxes}. Then the following are equivalent:
\begin{itemize}[leftmargin=.85cm,topsep=3pt,itemsep=3pt]
\item[\bf (i)] Their reduced flux-curvature cocycles are identified by
the automorphism \eqref{CycAutomorphism} of
$\cyc\,b^2\FR$.
\item[\bf (ii)] They form the NS correspondence of
Lem.~\ref{NSCorrespondence}, equivalently satisfy
\eqref{PoincareIdentity} with $P_2=\theta_B\theta_A$.

\item[\bf (iii)] With the reduced spinor identification
and sign conventions of Prop.~\ref{QuadraticMatching},
the fields satisfy the following transformations in
compatible aligned frames, where
\(s=r_A r_B\Phi_A=\sqrt{\Phi_A/\Phi_B}\).
\begin{center}
\begingroup
\renewcommand{\arraystretch}{1.35}
\begin{tabular}{@{}l@{\quad}l@{}}
\hline
\textbf{Field or component} & \textbf{Transformation} \\
\hline
Transverse coframe and spinor map
 & \(e_B^i=s\,e_A^i,\quad S=\sqrt{s}\,\mathrm{id}\)
   \quad\eqref{ScaleRules} \\
Spinor \(\kappa\)
 & \(2\overline\psi_A\kappa=(\dd\log s)_{\psi_A}\)
   \quad\eqref{KappaDefinition} \\
Basic fermionic coframe
 & \(\psi_B=\sqrt{s}\big(\psi_A+\Gamma_i\kappa\,e_A^i\big)\)
   \quad\eqref{BasicFermionRule} \\
Dilatino
 & \(\lambda_B=s^{-5/2}
      \big(\lambda_A-2\Phi_A\Gamma_{\ten}\kappa\big)\)
   \quad\eqref{DilatinoRule} \\
Winding spinor
 & \(\displaystyle
    \chi_B=\sqrt{s}\left(
      -\frac{\Gamma_{\ten}\chi_A}{r_A^2\Phi_A}
      +\frac{\Gamma_9\lambda_A}{r_A\Phi_A^2}
      -\frac{\Gamma_9^B\kappa}{r_A\Phi_A}\right)\)
   \quad\eqref{WindingSpinorRule} \\
\hline
\end{tabular}
\endgroup
\end{center}
The components of \(f_B=k_A\), \(k_B=f_A\), and \(h_B=h_A\)
with no \(\psi_A\) factor in the A-side coframe also match, as
expressed in \eqref{EvenCurvatureRule}, \eqref{EvenWindingRule},
and \eqref{EvenHorizontalRule}, respectively.

\end{itemize}
\end{theorem}
\begin{proof}
Lem.~\ref{NSCorrespondence} proves
\textup{(i)}$\Leftrightarrow$\textup{(ii)}.

For \textup{(ii)}$\Rightarrow$\textup{(iii)}, the
three-fermionic-leg component of the horizontal matching
relation $h_B=h_A$ first forces $U=0$ by
Prop.~\ref{HorizontalMatchingForcesCompatibility}.
Hence the basic coframes satisfy the triangular comparison
\eqref{GeneralComparison}. The two-fermionic-leg matching
conditions then give Prop.~\ref{QuadraticMatching},
the one-fermionic-leg matching conditions and the torsion
constraints give Prop.~\ref{FermionicMatching}, and the
remaining components give Prop.~\ref{EvenMatching}.

After this preliminary elimination of $U$, the remaining
component accounting in the A-side basic super-coframe is
\begin{center}
\small
\begin{tabular}{c|ccc}
\hline 
 & \bf Two $\psi_A$ factors
 & \bf One $\psi_A$ factor
 & \bf Zero $\psi_A$ factors\\ \hline
$f_B=k_A$
 & Prop.~\ref{QuadraticMatching}
 & Prop.~\ref{FermionicMatching}
 & Eq.~\eqref{EvenCurvatureRule}\\
$k_B=f_A$
 & Prop.~\ref{QuadraticMatching}
 & Prop.~\ref{FermionicMatching}
 & Eq.~\eqref{EvenWindingRule}\\
$h_B=h_A$
 & Prop.~\ref{QuadraticMatching}
 & Prop.~\ref{FermionicMatching}
 & Eq.~\eqref{EvenHorizontalRule}
 \\
 \hline 
\end{tabular}
\end{center}
The zero-fermionic-leg projection sets $\psi_A=0$ and
therefore sends $\psi_B$ to $v:=V_i e_A^i$ -- in particular,
the contributions from the fermionic coframe shift are
included.

Conversely, the even-coframe relation $e_B=se_A$ in
\textup{(iii)} already gives $U=0$. By the prescribed
horizontal flux expansions \eqref{hExpansion}, the
three-fermionic-leg component of $h_B-h_A$ therefore
vanishes identically. Props.~\ref{QuadraticMatching},
\ref{FermionicMatching}, and \ref{EvenMatching} show that
the relations in \textup{(iii)} give all the remaining
components listed above. Thus every coframe component
of \eqref{BasicMatching} holds, proving
\textup{(iii)}$\Rightarrow$\textup{(ii)}.

Finally, the computations are equivariant
under the supplied frame identifications and therefore
patch on the given bundles.
\end{proof}

Having established the on-shell T-duality (super-)geometrical transformations, we note below that the on-shell identity for the dilaton differential is in fact implied.
\begin{corollary}[\bf The scalar--dilatino identities are induced]\label{DerivedScalarIdentities}
Under the equivalent conditions of Thm.~\ref{GeometricalTDuality},
both geometries satisfy
\begin{align}\label{ScalarConstraint}
 \dd\Phi_\bullet=(\partial_a^\bullet\Phi_\bullet)E_\bullet^a
 +2\overline\Psi_\bullet\Gamma_{\ten}\lambda_\bullet,
 \qquad \bullet=A,B.
\end{align}
Thus neither identity is an additional assumption of the theorem.
\end{corollary}
\begin{proof}
\underline{\textit{The A-side identity}.} Write the initially unrestricted odd derivative as
$(\dd\Phi_A)_{\psi_A}=2\overline\psi_A\rho_A$.
Differentiating $r_B=s/(r_A\Phi_A)$ yields
\[
\dd r_B
\, =\, r_B\left(
\dd\log s-\frac{\dd r_A}{r_A}
-\frac{\dd\Phi_A}{\Phi_A}
\right)\, ,
\]
where its component along \(\psi_A\), using
\[
(\dd\log s)_{\psi_A}=2\overline\psi_A\kappa,
\qquad
(\dd r_A)_{\psi_A}
=2\overline\psi_A\Gamma_9\chi_A,
\qquad
(\dd\Phi_A)_{\psi_A}=2\overline\psi_A\rho_A,
\]
is 
\[
(\dd r_B)_{\psi_A}
\, = \, 
2r_B\overline\psi_A
\left(
\kappa-\frac{\Gamma_9\chi_A}{r_A}
-\frac{\rho_A}{\Phi_A}
\right).
\]

On the other hand, the radius identities
\eqref{ReducedTorsionAndRadius} give
\[
(\dd r_B)_{\psi_B}
\,=\,2\overline\psi_B\Gamma_9^B\chi_B\, .
\]
so that comparing the $\psi_A$ coefficients using \(
e_B^i=s e_A^i,\) and \(
\psi_B=\sqrt{s}\psi_A
+\sqrt{s}\,\Gamma_i\kappa e_A^i
\) gives
\[
 \sqrt{s}\,\Gamma_9^B\chi_B
 =r_B\left(\kappa-\frac{\Gamma_9\chi_A}{r_A}
                    -\frac{\rho_A}{\Phi_A}\right).
\]
Comparison with \eqref{WindingSpinorComparison}, already derived
from flux matching, forces 
$$
\rho_A=\Gamma_{\ten}\lambda_A \, ,
$$
which shows the $A$-side identity.

\smallskip 
\noindent
\underline{\textit{The B-side identity}.} Next differentiate $\Phi_B=s^{-2}\Phi_A$ and use the dilatino transformation rule
\eqref{DilatinoRule}:
\[
 (\dd\Phi_B)_{\psi_A}
 =2s^{-2}\,\overline\psi_A
       (\Gamma_{\ten}\lambda_A-2\Phi_A\kappa)
 =2\sqrt{s}\,\overline\psi_A\Gamma_{\ten}\lambda_B.
\]
Since $\psi_B=\sqrt{s}\psi_A+v$ with $v$ purely in the even
coframes, this is the B scalar identity in fermionic degree.
By construction, on each total space, the difference
$\dd\Phi_\bullet-2\overline\Psi_\bullet\Gamma_{\ten}\lambda_\bullet$
therefore has only even coframe components. Denoting their coefficients
by $\partial_a^\bullet\Phi_\bullet$ then yields \eqref{ScalarConstraint}.
\end{proof}
Note also that invariance along the circle says, more precisely,
\[
 r_\bullet\partial_9^\bullet\Phi_\bullet
 +2\overline\chi_\bullet\Gamma_{\ten}\lambda_\bullet=0\, ,
\]
i.e., the even circle-frame coefficient need not itself vanish.

\subsection*{Local Buscher rules}
In the string-frame normalization\footnote{In which one usually further identifies $\Phi_\bullet = e^{2\phi_\bullet/3} $ in terms of the usual dilaton \(\phi\)
(cf.~\cite[Eqs.~(2.11)--(2.13)]{Witten} for the type~IIA
circle-reduction convention). This identification is only needed below when imposing
the conventional dilaton transformation.} of the even coframes, one has 
\begin{align}\label{StringFrame}
E^a_{\bullet,\str}:=\sqrt{\Phi_\bullet}\,E_\bullet^a,
 \qquad e^i_{\bullet,\str}:=\sqrt{\Phi_\bullet}\,e_\bullet^i,
 \qquad R_\bullet:=\sqrt{\Phi_\bullet}\,r_\bullet\, ,
\end{align}
with the latter defined as the string-frame circle length via 
\[
E^9_{\bullet, \str}
\, =\, \sqrt{\Phi_\bullet}\,E^9_\bullet
=\sqrt{\Phi_\bullet}\,r_\bullet\,\theta_\bullet
=R_\bullet\theta_\bullet  \, . 
\]
Then \eqref{ScaleRules} substituted in
\eqref{StringFrame} gives the first two identities below, i.e., the even coframe and three-flux rules then read
\begin{align}\label{StringBuscher}
 e^i_{B,\str}\, =\, e^i_{A,\str},\qquad R_B\, =\, R_A^{-1},\qquad
 H_3^A\, =\, h_3+\theta_A\dd\theta_B,\qquad
 H_3^B\, =\, h_3+\theta_B\dd\theta_A.
\end{align}
These identities hold on super-spacetime, with the fermionic and
purely even components specified above. Note this already shows the famous radius inversion of T-duality in the string-frame. Moreover in local coordinates:

\begin{lemma}[\bf Local invariant potentials]
\label{LocalInvariantPotential}
Let $p\colon M\to N$ be a principal circle superbundle
with an invariant closed even three-superform $H_3$.
Over a sufficiently small trivializing neighbourhood
\(U\subset N\), choose an angular coordinate
\(y\in\FR/\mathbb Z\), with invariant one-form \(\dd y\).
Then there exist a 1-superform $b$ and a
2-superform $\mathcal B_0$ on $U$ such that
\[
 H_3=\dd\mathcal B,
 \qquad
 \mathcal B=\mathcal B_0+\dd y\,b
\]
is an invariant local potential, with pullbacks
from $U$ suppressed.
\end{lemma}
\begin{proof}
Write $\theta=\dd y+a$ and
$H_3=h_3+\theta k_2$ as in Lem.~\ref{Reduction}.
Since $\dd k_2=0$, the local Poincar\'e lemma gives
a one-superform $b$ on $U$ satisfying $k_2=-\dd b$.
Moreover, $f=\dd a$ and $\dd h_3=-fk_2$ imply
\[
 \dd(h_3-a\,\dd b)
 =-fk_2-f\,\dd b=0.
\]
Shrinking $U$ if necessary, choose a two-superform
$\mathcal B_0$ with
$\dd\mathcal B_0=h_3-a\,\dd b$, so that
\[
 \dd(\mathcal B_0+\dd y\,b)
 =h_3-a\,\dd b-\dd y\,\dd b
 =h_3+\theta k_2
 =H_3.
\]
The potential is invariant because $\mathcal B_0$
and $b$ are basic and $\dd y$ is invariant.
\end{proof}

\begin{corollary}[\bf Local potential form of the NS transformation]\label{LocalBuscher}
Choose a local circle coordinate and an invariant
A-side potential as in Lem.~\ref{LocalInvariantPotential},
so that
\[
 \theta_A=\dd y+a,\qquad
 \mathcal B_A=\mathcal B_0+\dd y\,b,\qquad
 H_3^A=\dd\mathcal B_A,
\]
where $a,b,\mathcal B_0$ are basic superforms. For a T-dual pair,
after a suitable choice of local circle trivialization
and two-form potential gauge, one has
\begin{align}\label{LocalPotentialRules}
 \theta_B=\dd\widetilde y-b,\qquad
 \mathcal B_B=\mathcal B_0-a b-\dd\widetilde y\,a,\qquad
 E^9_{B,\str}=R_A^{-1}(\dd\widetilde y-b).
\end{align}
The transverse string-frame coframes agree as in
\eqref{StringBuscher}.
\end{corollary}
\begin{proof}
Differentiating the A-side potential gives
\[
H_3^A\, =\, \dd\mathcal B_0-\dd y\,\dd b\, .
\]
Since $\mathcal B_0$ and $b$ are basic, contraction with
the normalized circle generator yields
\[
k_A\, =\,\iota_{K_A}H_3^A\, =\, -\dd b\, .
\]
The matching condition $f_B=k_A$ therefore implies
$\dd\theta_B=-\dd b$. After a local choice of dual-circle
coordinate, we may thus write\footnote{If initially
$\theta_B = \dd\widetilde y+a_B$, then
$\dd(a_B+b)=0$, so locally $a_B+b=\dd\sigma$
for a basic even function $\sigma$.
Replacing $\widetilde y$ by $\widetilde y+\sigma$
and retaining the same notation gives the displayed
formula. This changes the local trivialization while
preserving the circle generator and periodicity.}
\[
 \theta_B=\dd\widetilde y-b.
\]

Next, substituting $\dd y=\theta_A-a$ into the A-side
flux gives
\[
 H_3^A
 =\dd\mathcal B_0+a\,\dd b-\theta_A\,\dd b.
\]
Comparison with $H_3^A=h_3+\theta_A k_A$ identifies
the common horizontal component as
\[
 h_3=\dd\mathcal B_0+a\,\dd b.
\]
Since $f_A=\dd a$, the B-side flux required by
\eqref{CommonBasicForm} is therefore
\[
 H_3^B=h_3+\theta_Bf_A
 =\dd\mathcal B_0+a\,\dd b
   +(\dd\widetilde y-b)\dd a.
\]
This has the local potential
$\mathcal B_B=\mathcal B_0-a b-\dd\widetilde y\,a$,
as is verified directly:
\begin{align*}
 \dd\mathcal B_B
 &=\dd\mathcal B_0-(\dd a)b+a\,\dd b
   +\dd\widetilde y\,\dd a\\
 &=\dd\mathcal B_0+a\,\dd b
   +(\dd\widetilde y-b)\dd a.
\end{align*}
Any other local potential for the same flux differs
locally by an exact two-form, accounting for the
potential gauge freedom.

Finally, the string-frame circle coframe is
\[
 E^9_{B,\str}
 =R_B\theta_B
 =R_A^{-1}(\dd\widetilde y-b),
\]
using \eqref{StringBuscher}, which also gives the
equality of the transverse string-frame coframes.
\end{proof}

Below we show how these coframe and B-field potential transformations \eqref{LocalPotentialRules} encode the familiar Buscher rules in terms of metric and NS component
expressions. The superform statements
\eqref{LocalPotentialRules} are thus superspace versions without
restricting to bosonic coordinates or discarding fermionic fields.

\begin{lemma}[\bf Metric Buscher rules]\label{MetricBuscherRulesCoordinates}
Restricting on a bosonic coordinate patch of the bosonic body, let $g_A,g_B$ denote the (restricted)
string-frame metrics. In the local gauges of
Cor.~\ref{LocalBuscher}, the metric and NS-potential
components satisfy
\begin{align}\label{CoordinateBuscher}
 (g_B)_{\widetilde y\widetilde y}
 &=\frac1{(g_A)_{yy}},
 &
 (g_B)_{\widetilde y\mu}
 &=-\frac{(\mathcal B_A)_{y\mu}}{(g_A)_{yy}},
 \notag\\
 (\mathcal B_B)_{\widetilde y\mu}
 &=-\frac{(g_A)_{y\mu}}{(g_A)_{yy}},
 \notag\\
 (g_B)_{\mu\nu}
 &=(g_A)_{\mu\nu}
 -\frac{(g_A)_{y\mu}(g_A)_{y\nu}
       -(\mathcal B_A)_{y\mu}(\mathcal B_A)_{y\nu}}
       {(g_A)_{yy}},
 \notag\\
 (\mathcal B_B)_{\mu\nu}
 &=(\mathcal B_A)_{\mu\nu}
 -\frac{(g_A)_{y\mu}(\mathcal B_A)_{y\nu}
       -(\mathcal B_A)_{y\mu}(g_A)_{y\nu}}
       {(g_A)_{yy}}.
\end{align}
\end{lemma}
\begin{proof}
The coframe and potential rules give
\[
 g_A=g_\perp+R_A^2(\dd y+a)^2,
 \qquad
 g_B=g_\perp+R_A^{-2}(\dd\widetilde y-b)^2,
\]
with a common transverse metric $g_\perp$
\[
g_\perp\,=\, \eta_{ij}\,e^i_{A,\str}\otimes e^j_{A,\str}
       \, =\,  \eta_{ij}\,e^i_{B,\str}\otimes e^j_{B,\str}\, ,
\]
where squares
denote tensor products, and
\[
 \mathcal B_A=\mathcal B_0+\dd y\,b,
 \qquad
 \mathcal B_B=\mathcal B_0-a b-\dd\widetilde y\,a.
\]
Writing $a=a_\mu\dd x^\mu$ and $b=b_\mu\dd x^\mu$, we obtain
\[
 R_A^2=(g_A)_{yy},\qquad
 a_\mu=\frac{(g_A)_{y\mu}}{(g_A)_{yy}},\qquad
 b_\mu=(\mathcal B_A)_{y\mu}.
\]
Expanding the metrics and potentials, and eliminating
$(g_\perp)_{\mu\nu}$ and $(\mathcal B_0)_{\mu\nu}$,
gives \eqref{CoordinateBuscher}.
\end{proof}

These are the classical Buscher rules
\cite{Buscher1987,Buscher1988}.
For an explicit derivation of the metric rules from
transformed vielbeins (coframes), together with the accompanying
NS two-form rules as above, see also
\cite[\S4.2.1, Eqs.~(4.27)--(4.31)]{Schreiber2004}.

\begin{remark}[\bf Buscher rules and the additional dilaton condition]
The preceding metric and NS-potential rules leave the relative scale
\(s\) undetermined. The additional input Buscher rule for the dilaton
\cite{Buscher1988} reads\footnote{The dilaton shift is required to preserve one-loop conformal
invariance of the dual sigma model \cite{Buscher1987}. In the worldsheet
path integral it arises from the functional determinant produced by
integrating out the auxiliary gauge field \cite{Buscher1988}. In light
of this quantum origin, it is natural that our classical superspace
coframe relations alone leave the relative scale \(s\) undetermined.}
\[
  \phi_B-\phi_A \,=\, -\log R_A\,.
\]
Since \(\Phi=e^{2\phi/3}\) and \(\Phi_B=\Phi_A/s^2\), we have
\(\phi_B-\phi_A=-3\log s\). Hence the dilaton rule is equivalent
to 
$$
s^3=R_A\, ,
$$ which in turn fixes the physical fermionic T-duality transformations from Prop. \ref{FermionicMatching}.

Equivalently, this dilaton rule is the condition that the aligned transverse coframes agree in
nine-dimensional Einstein frame. Indeed, the Einstein-frame coframe
obtained by circle reduction is (cf.~\cite{BergshoeffHullOrtin})
\[
  e_{\mathrm{Ein}}^i
  \,=\, \bigl(R\,e^{-2\phi}\bigr)^{1/7}\,e_{\mathrm{str}}^i
\]
The transverse string-frame coframes already agree. Thus the
Einstein-frame coframes agree precisely when
\(R_B e^{-2\phi_B}=R_A e^{-2\phi_A}\), which, by
\(R_B=R_A^{-1}\), is exactly the dilaton rule above.
\end{remark}

\begin{remark}[\bf Comparison with fermionic T-duality rules]
Upon imposing the Buscher dilaton rule \(s^3=R_A\), the fermionic
transformations \eqref{BasicFermionRule}--\eqref{WindingSpinorRule}
appear to agree, up to conventions and field redefinitions, with
the superspace rules of 
\cite[Eqs.~(A.6)--(A.9)]{BandosJulia} and, at the component level,
with the gravitino and dilatino rules of
 \cite[Eqs.~(28)--(29)]{Hassan}. In particular, since
\(\dd\log s=\tfrac13\dd\log R_A\), the spinor \(\kappa\) in the
fermionic coframe shift encodes the spinorial derivative of the
string-frame circle radius that appears in the corresponding
superspace formulas.
\end{remark}

\Needspace{25\baselineskip}
\subsection{Super-geometry reconstruction from a supplied flux correspondence}

We now turn the implication
\textup{(ii)}$\Rightarrow$\textup{(iii)} of
Thm.~\ref{GeometricalTDuality} into a reconstruction result.
Starting with the A-side geometry and a supplied dual flux
correspondence, we construct the B-side super-coframe and determine
the condition for a compatible metric spin connection to exist.

\begin{theorem}[\bf Reconstruction with general relative scale]\label{Reconstruction}
Let \(M_A\to N\) carry the A-side data of
Ass.~\ref{GeometricData}, with a closed NS super-flux of
Def.~\ref{PrescribedFluxes}.
Let \(p_B\colon M_B\to N\) be a principal circle super-bundle
with connection \(\theta_B\) and closed invariant
three-superform \(H_3^B\), such that
\((M_A,\theta_A,H_3^A)\) and \((M_B,\theta_B,H_3^B)\)
are in NS T-duality correspondence, equivalently satisfy
\eqref{PoincareIdentity}.
Using \(P_N:=P_A^{\mathrm{red}}/S^1\),\footnote{Recall, here \(P_A^{\mathrm{red}}\subset P_A\) is the
principal \(\Spin(1,8)\) subbundle on $M_A$ adapted
to the normalized circle direction \(K_A/r_A\).
Projectability allows it to descend to
\(P_N=P_A^{\mathrm{red}}/S^1\) over \(N\).} equip \(M_B\) with the principal spin bundle \(P_B\)
and its associated IIB spinor bundle \(\mathcal S_B\),
\begin{align}\label{ReconstructionSpinBundles}
 P_B&:=p_B^*P_N\times_{\Spin(1,8)}\Spin(1,9),&
 \mathcal{S}_B
:=P_B\times_{\Spin(1,9)}
  (\mathbf{16}\oplus\mathbf{16})\, .
\end{align}
Use the reduced spinor identification and sign conventions
of Prop.~\ref{QuadraticMatching} and 
choose an even basic superfunction \(s\) with positive body to define \(\kappa\) by
\begin{align}\label{ReconstructionScaleShift}
 2\overline\psi_A\kappa\, := \, (\dd\log s)_{\psi_A}.
\end{align}
Then the following hold.
\begin{enumerate}[leftmargin=.85cm,topsep=3pt,itemsep=4pt]
\item[\bf (i)] \textbf{Coframe and flux reconstruction.}
The fields
\begin{align}\label{ReconstructionFields}
 E_B^i&=s\,e_A^i,\qquad E_B^9=r_B\theta_B,\qquad
 r_B=\frac{s}{r_A\Phi_A},\qquad \Phi_B=\frac{\Phi_A}{s^2},\notag\\
 \Psi_B&=\psi_B+\chi_B\theta_B,\qquad
 \psi_B=\sqrt{s}\big(\psi_A+\Gamma_i\kappa e_A^i\big),\notag\\
 \lambda_B&=s^{-5/2}\big(\lambda_A-2\Phi_A\Gamma_{\ten}\kappa\big),\notag\\
 \chi_B&=\sqrt{s}\left(
 -\frac{\Gamma_{\ten}\chi_A}{r_A^2\Phi_A}
 +\frac{\Gamma_9\lambda_A}{r_A\Phi_A^2}
 -\frac{\Gamma_9^B\kappa}{r_A\Phi_A}\right)
\end{align}
define a super-coframe and scalar partners on $M_B$ in which the
given $H_3^B$ has the prescribed IIB expansion \eqref{HExpansion}.
Its purely even coefficients are uniquely specified by
\eqref{EvenWindingRule}--\eqref{EvenHorizontalRule}, with
$v=\sqrt{s}\Gamma_i\kappa e_A^i$; the remaining curvature
coefficients obey \eqref{EvenCurvatureRule}.

\item[\bf (ii)] \textbf{Supertorsion compatibility and uniqueness for fixed scale.}
These fields admit a metric spin connection satisfying the IIB
bosonic supertorsion constraint if and only if the on-shell dilaton relation (Rem. \ref{ScalarIdentityRole}) is satisfied
\begin{align}\label{ReconstructionScalarHypothesis}
 (\dd\Phi_A)_{\psi_A}=2\overline\psi_A\Gamma_{\ten}\lambda_A.
\end{align}
Under this equivalent condition, the pair satisfies
Thm.~\ref{GeometricalTDuality}. For fixed $s$, this is the unique supertorsion-constrained
NS reconstruction satisfying the stated geometric and flux
hypotheses, with the prescribed reduced spin-bundle
identification, up to the allowed frame transformations.
Conversely, every such reconstruction is locally of this
form for its relative scale $s$.

\item[\bf (iii)] \textbf{Special choices of scale.}
The choice $s=1$ gives $\kappa=0$, $e_B=e_A$, $\psi_B=\psi_A$
and $\Phi_B=\Phi_A$, providing one reconstruction without imposing
the physical dilaton rule. If, instead, one requires the latter, 
\begin{align}\label{PhysicalDilatonHypothesis}
 \Phi_\bullet=e^{2\phi_\bullet/3},\qquad
 \phi_B=\phi_A-\log R_A,\qquad R_A=r_A\sqrt{\Phi_A},
\end{align}
then, under \eqref{ReconstructionScalarHypothesis}, the scale and
shift are fixed by
\begin{align}\label{PhysicalScaleAndShift}
 s=R_A^{1/3},\qquad
 \kappa=\frac{\Gamma_9\chi_A}{3r_A}
             +\frac{\Gamma_{\ten}\lambda_A}{6\Phi_A}.
\end{align}
The corresponding fields are those of \eqref{ReconstructionFields};
in particular
\[
 \lambda_B=\frac23s^{-5/2}\left(\lambda_A+
                         \frac{\Phi_A}{r_A}\Gamma_9^B\chi_A\right).
\]
This fixes the reconstruction for the supplied circle, connection,
flux and compatible spin data, up to the same frame transformations.
\end{enumerate}
\end{theorem}
\begin{proof}
\emph{For (i):} By Lem.~\ref{NSCorrespondence}, the correspondence
assumption is equivalent to $f_B=k_A$, $k_B=f_A$, $h_B=h_A$;
in particular $H_3^B=h_A+\theta_Bf_A$.
Relative to $(e_A,\theta_B,\psi_A)$, the displayed coframe change
is triangular with invertible diagonal, since $s,r_A,\Phi_A$
have positive bodies. The formulas are tensorial under the supplied
reduced Spin identification and hence patch as bundle-valued forms.

The quadratic and one-fermion coefficient computations of
Props.~\ref{QuadraticMatching} and \ref{FermionicMatching},
read as algebraic substitutions of \eqref{ReconstructionFields},
show that the positive-fermion coefficients of the given $H_3^B$
have exactly the prescribed form. These substitutions do not
require a B-side spin connection or the scalar differential identity.
The remaining coefficients define $(H_3^B)_{abc}$, and
Prop.~\ref{EvenMatching} gives their explicit equations. Thus
the prescribed expansion reproduces the entire given superform.

\emph{For (ii):} Assume \eqref{ReconstructionScalarHypothesis}.
We first construct the basic metric connection \(W_B\) on \(N\).
Writing \(W\) for the A-side basic connection, we have
\[
 \dd e_A^i+W^i{}_j e_A^j
 =\overline\psi_A\Gamma^i\psi_A.
\]
Substituting the reconstructed coframes into the required
B-side equation gives
\[
 \dd(se_A^i)+W_B{}^i{}_j\,s e_A^j
 =s\,\overline{(\psi_A+\Gamma_k\kappa e_A^k)}
       \Gamma^i(\psi_A+\Gamma_l\kappa e_A^l).
\]
We solve this equation by comparing its components in the
A-side basic super-coframe.

The component with two \(\psi_A\) factors is \(s\) times the (two \(\psi_A\)-factor of the)
A-side torsion equation and hence already holds.
In the component with one \(\psi_A\) factor, differentiating
\(s e_A^i\) contributes \((\dd s)_{\psi_A}e_A^i\), while the
right-hand side contributes the cross terms between
\(\psi_A\) and \(\Gamma_k\kappa e_A^k\).
Dividing by $s$ and using
\[
 (\dd\log s)_{\psi_A}\, =:\, 2\overline\psi_A\kappa \, ,
\]
this component becomes
\[
(\dd\log s)_{\psi_A}e_A^i
+(W_B{}^i{}_j-W^i{}_j)_{\psi_A}e_A^j
=
2\overline\psi_A\Gamma^i\Gamma_j\kappa\,e_A^j.
\]
Using the Clifford relations $\Gamma^{i}\Gamma_{j} = \delta^i{}_j + \Gamma^{i}{}_j$, these terms are matched by
\[
 (W_B^{ij}-W^{ij})_{\psi_A}
 =2\overline\psi_A\Gamma^{ij}\kappa.
\]
This correction is antisymmetric in \(i,j\), as required for
a $\mathrm{Spin}(1,8)$ connection.

After division by \(s\), the remaining discrepancy of the full (basic) torsion equation between its
right-hand side and the already determined terms on the left
has the form \(\tfrac12D^i{}_{jk}e_A^{jk}\).
The remaining connection correction is \(C^{ij}{}_k e_A^k\),
where metric compatibility requires \(C_{ijk}=-C_{jik}\).
Matching the two-even-coframe component therefore amounts to
\[
 C^i{}_{jk}e_A^k\wedge e_A^j
 =\tfrac12D^i{}_{jk}e_A^{jk},
 \qquad
 D_{ijk}=C_{ikj}-C_{ijk}.
\]
Using metric antisymmetry and cyclically permuting the indices
gives the unique solution
\[
 C_{ijk}
 =\tfrac12\bigl(D_{kij}-D_{ijk}-D_{jki}\bigr).
\]
This is the algebraic contorsion isomorphism. Its formula applies
equally over superfunctions and completes the construction of
the horizontal metric connection \(W_B\) for arbitrary \(s\).
The scalar identity \eqref{ReconstructionScalarHypothesis}
has not yet been used.

We next verify the radius identity required by the
B-side circle torsion equation \eqref{ReducedTorsionAndRadius}. Differentiating
\(r_B=s/(r_A\Phi_A)\) gives
\[
 \dd r_B
 =r_B\bigl(\dd\log s-\dd\log r_A-\dd\log\Phi_A\bigr).
\]
Taking its \(\psi_A\) component and using
\eqref{ReconstructionScaleShift}, the A-side radius identity
in \eqref{ReducedTorsionAndRadius}, and the dilaton relation
\eqref{ReconstructionScalarHypothesis}, we obtain
\[
 (\dd r_B)_{\psi_A}
 =2r_B\overline\psi_A\left(
 \kappa-\frac{\Gamma_9\chi_A}{r_A}
        -\frac{\Gamma_{\ten}\lambda_A}{\Phi_A}\right).
\]
By the formula for \(\chi_B\) in
\eqref{ReconstructionFields}, this equals
\[
 2\sqrt{s}\,\overline\psi_A\Gamma_9^B\chi_B.
\]
Since \(e_B=se_A\), the two even coframes span the same
subbundle, and modulo that subbundle
\(\psi_B=\sqrt{s}\psi_A\). Thus the preceding equality
is precisely
\[
 (\dd r_B)_{\psi_B}
 =2\overline\psi_B\Gamma_9^B\chi_B.
\]

Next, the coefficient identities for \(f_B=k_A\), expressed in
the reconstructed coframe, likewise give
\begin{align}\label{ReconstructionCurvature}
 f_B={}&\frac12f_{B,ij}e_B^{ij}
 +\frac2{r_B^2}\big(\,\overline\psi_B\Gamma_i\chi_B\big)e_B^i
 +\frac1{r_B}\overline\psi_B\Gamma_9^B\psi_B.
\end{align}
We may therefore write
\[
 \dd r_B=u_i e_B^i+
 2\overline\psi_B\Gamma_9^B\chi_B
\]
and define the full B-side connection by
\begin{align}\label{ReconstructionConnection}
 \omega_B^{ij}
 &=W_B^{ij}-\frac{r_B^2}{2}f_B^{ij}\theta_B,
 \notag\\*
 \omega_B^{i9}
 &=-\frac{r_B}{2}f_B{}^i{}_j e_B^j
   +\frac2{r_B}\overline\psi_B\Gamma^i\chi_B
   -u^i\theta_B.
\end{align}
The remaining entries follow by metric antisymmetry.
The curvature terms account for the circle connection,
the spinor term supplies the mixed horizontal--circle
fermionic torsion, and the \(u^i\) term accounts for the
even derivative of the radius.
All corrections are tensorial under changes of adapted
spin frame, so these local expressions define a global
metric spin connection.

It remains to check the full torsion equation.
In the transverse directions, substituting
\eqref{ReconstructionConnection} makes the curvature
terms cancel. The horizontal torsion equation then gives
\[
 \dd E_B^i+\omega_B{}^i{}_bE_B^b
 =\overline\psi_B\Gamma^i\psi_B
  +2\big(\,\overline\psi_B\Gamma^i\chi_B\big)\theta_B
 =\overline\Psi_B\Gamma^i\Psi_B.
\]
For the circle direction, set
\[
 \beta^i
 =-\frac{r_B}{2}f_B{}^i{}_j e_B^j
  +\frac2{r_B}\overline\psi_B\Gamma^i\chi_B,
 \qquad
 \omega_B^{i9}=\beta^i-u^i\theta_B.
\]
Using \(E_B^9=r_B\theta_B\) and metric antisymmetry,
the even radius-derivative terms cancel, leaving
\[
 \dd E_B^9+\omega_B{}^9{}_iE_B^i
 =r_Bf_B-\beta_i e_B^i
  +2\big(\,\overline\psi_B\Gamma_9^B\chi_B\big)\theta_B.
\]
Equation \eqref{ReconstructionCurvature} implies
\[
 r_Bf_B-\beta_i e_B^i
 =\overline\psi_B\Gamma_9^B\psi_B.
\]
Consequently,
\[
 \dd E_B^9+\omega_B{}^9{}_iE_B^i
 =\overline\psi_B\Gamma_9^B\psi_B
  +2\big(\, \overline\psi_B\Gamma_9^B\chi_B\big)\theta_B
 =\overline\Psi_B\Gamma_9^B\Psi_B.
\]
This proves sufficiency of
\eqref{ReconstructionScalarHypothesis}.

Conversely, suppose that the reconstructed fields admit
a metric spin connection satisfying the B-side torsion
constraint. Part~(1) supplies the prescribed flux expansion,
so the pair satisfies the hypotheses of
Thm.~\ref{GeometricalTDuality}.
Cor.~\ref{DerivedScalarIdentities} then implies
\eqref{ReconstructionScalarHypothesis}, proving necessity.

Finally, consider any reconstruction satisfying the stated
geometric and flux hypotheses with the prescribed reduced
spin-bundle identification. Horizontal NS matching and
Prop.~\ref{HorizontalMatchingForcesCompatibility} force
its coframe comparison to have the form
\eqref{GeneralComparison}. The transformation rules of
Thm.~\ref{GeometricalTDuality} therefore apply.
For fixed \(s\), equation \eqref{KappaDefinition} fixes
\(\kappa\), and these rules fix all fields in
\eqref{ReconstructionFields}. The supplied flux fixes its
remaining even coefficients.
The horizontal contorsion argument and the circle torsion
equations fix the metric spin connection as
\eqref{ReconstructionConnection}.
This proves uniqueness up to the stated frame
transformations, and shows that every such reconstruction
is locally of the displayed form for its relative scale \(s\).

\emph{For (iii):} The constant choice $s=1$ has $\kappa=0$.
Alternatively \eqref{PhysicalDilatonHypothesis} gives
$\Phi_B=\Phi_A R_A^{-2/3}$, so \eqref{ReconstructionFields}
forces $s=R_A^{1/3}$. The A radius and scalar identities give
\[
 (\dd\log s)_{\psi_A}
 =2\overline\psi_A\left(
       \frac{\Gamma_9\chi_A}{3r_A}
       +\frac{\Gamma_{\ten}\lambda_A}{6\Phi_A}\right).
\]
This proves \eqref{PhysicalScaleAndShift}, where substitution gives the
stated dilatino expression. Uniqueness now follows from (2).
\end{proof}

\Needspace{5\baselineskip}
\begin{remark}[\bf Scope of reconstruction]
The scalar hypothesis is available for the on-shell IIA data in
\cite{GS-IIA}\cite{CarrGatesOerter}\cite{
CederwallEtAl}. It is not needed for the prescribed dual flux
expansion, but is necessary and sufficient for its reconstructed
geometry to satisfy the bosonic supertorsion constraint.
The scale $s$ remains free, with its odd derivative determining $\kappa$.
The physical dilaton rule selects the scale in
Thm.~\ref{Reconstruction}(3), rather than following from NS matching.

The theorem constructs geometry on a supplied dual circle with its
connection, flux correspondence and compatible spin data.
Cor.~\ref{Existence} below constructs such data from a projectable
IIA spin structure and integral NS flux. 
\end{remark}

\subsection{Topology change and reconstruction of the dual bundle}

We now construct the dual circle bundle and flux correspondence
required by Thm.~\ref{Reconstruction}, using integrality of
the A-side winding class. Before that, the following is the superspace counterpart of the
Chern-class and flux exchange of
\cite[Eq.~(1.8) and the subsequent Gysin-sequence argument]{BouwknegtEvslinMathai}.

\begin{corollary}[\bf Curvature--winding exchange]\label{TopologyChange}
Every correspondence of
Lem.~\ref{NSCorrespondence} satisfies the real cohomology relations
\begin{align}\label{RealChernSwap}
 c_1(M_B)_{\FR}=(p_A)_* \big[H_3^A\big],\qquad
 c_1(M_A)_{\FR}=(p_B)_*\big[H_3^B\big],\qquad
 c_1(M_A)_{\FR}\cup c_1(M_B)_{\FR}=0.
\end{align}
If in addition compatible integral NS classes and an integral
T-duality refinement are supplied, these become integral
Chern-class/winding-class exchange relations. Distinct exchanged
Chern classes may give different total-space topologies.
\end{corollary}
\begin{proof}
For an invariant form with period-one fiber, fiber integration is
the descended contraction with its fundamental vector field.
Thus $f_B=k_A$ and $f_A=k_B$ give the first two relations.
The last follows from $\dd h_3=-f_Af_B$. The de Rham cohomology of
a smooth supermanifold is identified with that of its body, so these
are the characteristic-class relations on the underlying ordinary
bundles as well. Under the stated integral refinement, the same
relations hold for the chosen integral classes \cite[p.~3]{BouwknegtEvslinMathai}. The same integral first Chern class classifies both the
underlying ordinary circle bundle over \(N_{\mathrm{body}}\)
and the principal circle superbundle over \(N\), as recalled
in the proof of Cor.~\ref{Existence} below.
Distinct exchanged Chern classes may therefore yield
different total-space topologies.
\end{proof}

Integrality of the winding class \([k_A]\) further allows us
to construct the B-side circle bundle and flux correspondence
required by Thm.~\ref{Reconstruction}, following the topological
T-duality construction of
\cite[\S3.1]{BouwknegtEvslinMathai}.

\begin{corollary}[\bf Existence of a geometric superspace T-dual]
\label{Existence}
Let \(p_A:M_A\to N\) carry the A-side data of
Ass.~\ref{GeometricData}, with a closed invariant NS super-flux
\(H_3^A\) of Def.~\ref{PrescribedFluxes} having integral
periods.\footnote{It suffices that the descended contraction
\(k_A=\iota_{K_A}H_3^A\) have integral periods. A choice of
integral lift of its de Rham class specifies the dual Chern
class, including its torsion information.}
Then the following hold.
\begin{enumerate}[leftmargin=.8cm,topsep=3pt,itemsep=4pt]
\item[\bf (i)]
There exists a principal circle superbundle
\(p_B:M_B\to N\) with connection \(\theta_B\) and closed
invariant three-superform \(H_3^B\) such that
\begin{align}\label{ExistenceCircleFlux}
 \dd\theta_B=k_A,\qquad
 H_3^B=h_A+\theta_Bf_A,\qquad
 f_A=\dd\theta_A,\quad
 h_A=H_3^A-\theta_Ak_A.
\end{align}
These data satisfy \eqref{PoincareIdentity} and hence form
an NS T-duality correspondence with the A-side data.

\item[\bf (ii)]
The projectable A-side spin structure supplies the $\mathrm{Spin}(1,8)$ structure
\(P_N=P_A^{\mathrm{red}}/S^1\), and the construction
\eqref{ReconstructionSpinBundles} equips \(M_B\) with
compatible spin and IIB spinor bundles.

\item[\bf (iii)]
For every even basic \(s\) with positive body,
Thm.~\ref{Reconstruction} supplies a super-coframe and
scalar partners in which \(H_3^B\) has the prescribed
IIB expansion. These admit a metric spin connection
satisfying the bosonic supertorsion constraint if and only if
\begin{align}\label{ExistenceScalarCriterion}
 (\dd\Phi_A)_{\psi_A}
 =2\overline\psi_A\Gamma_{\ten}\lambda_A.
\end{align}
Under this condition the pair satisfies
Thm.~\ref{GeometricalTDuality}. For fixed circle, connection,
flux and reduced spin-bundle identification, the reconstruction
is unique up to the allowed frame transformations once \(s\)
is fixed. The Buscher dilaton rule selects \(s=R_A^{1/3}\).
\end{enumerate}
\end{corollary}
\begin{proof}
We apply the circle-bundle and flux construction of
\cite[\S3.1, Eqs.~(3.2)--(3.6)]{BouwknegtEvslinMathai}
to the present smooth superspace data.
By Lem.~\ref{Reduction}, \(k_A\) is basic and closed,
\(\dd h_A=-f_Ak_A\), and, with our period-one circle
normalization, \(k_A=(p_A)_*H_3^A\). Thus \(k_A\) has
integral periods.\footnote{Here
\(j_N^*k_A=(p_{A,\mathrm{body}})_*j_A^*H_3^A\), where
\(j_N\) and \(j_A\) are the body inclusions. Integrality
therefore follows from the integral cohomology pushforward
along the oriented, period-one circle fiber.}

Let \(\mathcal O_{N,\bar 0}\) denote the sheaf of \textit{even} real
superfunctions and \(\mathcal U_N\) the sheaf of smooth
supermanifold morphisms to \(S^1=\FR/\mathbb Z\).
The exponential map gives an exact sequence of sheaves
on \(N_{\mathrm{body}}\),
\[
 0\longrightarrow\underline{\mathbb Z}
 \longrightarrow\mathcal O_{N,\bar 0}
 \xrightarrow{\exp(2\pi i\,\cdot)}\mathcal U_N
 \longrightarrow 0.
\]
Local exactness follows by lifting through the covering
\(\FR\to S^1\), just as in the smooth manifold case. Similarly, smooth supermanifolds admit partitions of
unity by \textit{even} superfunctions
\cite[Prop.~4.2.7]{CarmeliCastonFioresi}, so
\(\mathcal O_{N,\bar 0}\) is fine and has vanishing
higher sheaf cohomology. All these sheaves are defined on the common underlying
topological space \(|N|=|N_{\mathrm{body}}|\), whose
constant-sheaf cohomology agrees with the singular
cohomology of the body. The connecting homomorphism
therefore gives
\[
 H^1(N_{\mathrm{body}};\mathcal U_N)
 \xrightarrow{\;\cong\;}
 H^2(N_{\mathrm{body}};\mathbb Z).
\]
Here
\(\mathcal U_N(U)=\operatorname{Hom}_{\mathrm{SMan}}(N|_U,S^1)\).
Thus a cocycle on an open cover \(\{U_\alpha\}\) of the body
consists of supermanifold morphisms
\(g_{\alpha\beta}:N|_{U_\alpha\cap U_\beta}\to S^1\),
including their possible nilpotent dependence.
These glue the local products \(N|_{U_\alpha}\times S^1\)
to a principal circle superbundle (cf.~\cite[Thm.~2.4]{Eder}), and coboundaries give
changes of trivialization. Hence the left-hand side
classifies principal circle superbundles over \(N\).
By naturality of the exponential sequence under restriction
to the body, the displayed connecting homomorphism extracts
the first Chern class of the underlying circle bundle.

Choose an integral lift of \([k_A]\) and a corresponding
transition cocycle. Gluing the local products \(N|_{U_\alpha}\times S^1\)
constructs the principal circle superbundle \(M_B\)
.
For any initial connection \(\theta_B^0\), which exists by patching
local connections with an even partition of unity, its curvature
and \(k_A\) represent the same de Rham class. Hence
\(k_A-\dd\theta_B^0=\dd\alpha\) for a one-superform
\(\alpha\) on \(N\), and
\(\theta_B=\theta_B^0+p_B^*\alpha\) has curvature \(k_A\).

Defining \(H_3^B\) by \eqref{ExistenceCircleFlux}, we obtain,
with pullbacks understood,
\[
 \dd H_3^B=-f_Ak_A+k_Af_A=0,
 \qquad
 q_A^*H_3^A-q_B^*H_3^B
 =\theta_Ak_A-\theta_Bf_A
 =\dd(\theta_B\theta_A).
\]
The constructed form is invariant, so this proves \textup{(1)}.

The lifted circle action preserves \(P_A^{\mathrm{red}}\)
and commutes with its right \(\Spin(1,8)\)-action.
Its quotient therefore defines \(P_N\), and
\eqref{ReconstructionSpinBundles} gives \textup{(2)}.

All hypotheses of Thm.~\ref{Reconstruction} are now
satisfied. Its conclusions give the reconstructed fields,
the equivalence between \eqref{ExistenceScalarCriterion}
and torsion compatibility, uniqueness for fixed scale
and correspondence data, and the Buscher specialization.
This proves \textup{(3)}.
\end{proof}

\begin{example}[\bf A change of total-space topology]
This is the standard Hopf-circle example of topology change under
T-duality \cite[\S3]{AlvarezEtAlGlobal}, with its integral flux
interpretation as in \cite[\S1]{BouwknegtEvslinMathai}. At the level of the underlying circle and flux data, take a base
with body $\FR^{1,6}\times S^2$. A trivial  circle bundle A with one unit
of winding NS three-flux has a T-dual  circle bundle B whose first Chern class
is the generator of $H^2(S^2;\mathbb Z)$. Thus the bodies are
$\FR^{1,6}\times(S^2\times S^1)$ and
$\FR^{1,6}\times S^3$, respectively. The cup-product obstruction
vanishes here. This illustrates the topological implication of the
correspondence.
\end{example}

\section{Outlook}\label{OutlookSection}
\paragraph{RR-fluxed super-geometric T-duality}
On the IIA side, the super-$L_\infty$ algebraic blueprint of T-duality contains also super-cocycles $(F_2,F_4,F_6, F_8, F_{10})$ (cf. \cite{FiorenzaSatiSchreiber}\cite{GSS-T}). These are mapped to their IIB incarnations under an extension of the cyclification automorphism of $\mathrm{cyc}\, b^2 \FR\cong \mathrm{cyc} \, \frak{l} B^{2}U(1)$ to an automorphism of rational cyclified twisted K-theory classifying spaces
\begin{equation}
\label{TDualityOnCyclifiedKFibration}
  \begin{tikzcd}[row sep=24pt]
    \mathrm{cyc}
    \,
    \mathfrak{l}
    \big(
      \Sigma^{\mathcolor{purple}{0}}\mathrm{KU}
      \!\sslash\!
      B\mathrm{U}(1)
    \big)
    \ar[
      rr,
      <->,
      "{ \sim }"
    ]
    \ar[
      d,
      ->>
    ]
    &&
    \mathrm{cyc}
    \,
    \mathfrak{l}
    \big(
      \Sigma^{\mathcolor{purple}{1}}\mathrm{KU}
      \!\sslash\!
      B\mathrm{U}(1)
    \big)
    \ar[
      d,
      ->>
    ]
    \\
    \mathrm{cyc}\,
    \mathfrak{l}
    B^2 \mathrm{U}(1)
    \ar[
      rr,
      <->,
      "{ \sim }"
    ]
    &&
    \mathrm{cyc}\,
    \mathfrak{l}
    B^2 \mathrm{U}(1)
    \mathrlap{\, ,}
  \end{tikzcd}
\end{equation}
with the expected effect of swapping ``winding'' and ``non-winding modes'' of the super-cocycles (cf. Thm 2.30 \cite{GSS-T}).

We expect that there is a special super-spacetime formulation of IIA supergravity,  along the lines of \cite{CederwallEtAl}\cite{CarrGatesOerter}, involving corresponding global extension flux-forms $(F_2^s, F_4^s,F_6^s, F_8^s,F_{10}^s)$ which together with the super NS-flux $H_{3,A}^s$ form a $\mathfrak{l}
    \big(
      \Sigma^{\mathcolor{purple}{0}}\mathrm{KU}
      \!\sslash\!
      B\mathrm{U}(1)
    \big)$-cocycle on IIA super-spacetime.\footnote{This will necessarily be equivalent, at the level of on-shell super-smooth sets, to the $\mathrm{cyc} \, \mathfrak{l} S^4$ formulation of \cite{GS-IIA}.}
Working on a symmetric $S^1$-bundle IIA super-spacetime, along with an super-geometric IIB T-dual as described in this manuscript, then passing these super-RR-fluxes through the rational cyclified twisted K-theory isomorphism will result in a $ \mathfrak{l}
    \big(
      \Sigma^{\mathcolor{purple}{1}}\mathrm{KU}
      \!\sslash\!
      B\mathrm{U}(1)
    \big)$-valued cocycle of a specified super-coframe expansion. Provided these transported coframe expansions are compatible
with the IIB superspace torsion constraints, they define a
superspace system with the field content and local supersymmetry
of IIB supergravity. Uniqueness of the latter then identifies
the equations implied by the super-Bianchi identities with
the IIB equations of motion, up to conventions and field
redefinitions, while at the same time encoding the full T-duality Buscher rules and topology change of the underlying (super-)spacetime as shown in the current manuscript. This would extend the present NS correspondence to a derivation
of the full on-shell supergravity T-duality rules from the
superspace flux correspondence.

\paragraph{Flux-quantized super-geometric T-duality}
For the sake of argument, one may then choose to flux-quantize
the IIA and IIB RR superfields in the corresponding twisted
differential K-theories, lifting their rational on-shell
incarnations through the differential character maps
\cite{SatiSchreiberFluxQuantization,GSS-Survey}.
This implements on superspace the customary twisted
K-theory hypothesis for RR-flux quantization.
Assuming the preceding RR superspace construction,
an equivalence of the resulting flux-quantized on-shell
theories would follow from a lift of
\eqref{TDualityOnCyclifiedKFibration} to a commutative
diagram of equivalences of the corresponding non-rational
classifying spaces,
\begin{equation}
\label{IntegralTDualityOnCyclifiedKFibration}
  \begin{tikzcd}[row sep=24pt, column sep=45pt]
    \mathrm{Cyc}\,
    \big(
      \Sigma^{\mathcolor{purple}{0}}\mathrm{KU}
      \!\sslash\! B\mathrm{U}(1)
    \big)
    \ar[r, dashed, "{\sim}"]
    \ar[d]
    &
    \mathrm{Cyc}\,
    \big(
      \Sigma^{\mathcolor{purple}{1}}\mathrm{KU}
      \!\sslash\! B\mathrm{U}(1)
    \big)
    \ar[d]
    \\
    \mathrm{Cyc}\,B^2\mathrm{U}(1)
    \ar[r, "{\sim}"]
    &
    \mathrm{Cyc}\,B^2\mathrm{U}(1)
    \mathrlap{\,,}
  \end{tikzcd}
\end{equation}
together with a compatible differential refinement inducing
the on-shell superform transformations. Here
\(\mathrm{Cyc}=\mathrm{Map}(S^1,-)\!\sslash\! S^1 \) denotes the topological cyclification, and the
lower equivalence exchanges the circle and winding classes.

We leave this lift, and the plausible existence of analogous T-dualities
for different choices of (nonabelian) flux-quantization laws, to future work.
The latter include the cyclified Cohomotopy formulation
of \cite{GS-IIA} and its small-cyclification refinements
studied by 
\cite{GolubSatiSchreiberSmallCyclification}.



\begin{thebibliography}{CGNSW}
\bibitem[A]{Ammann}
B. Ammann, \textit{The Dirac operator on collapsing $S^1$-bundles},
S\'emin. Th\'eor. Spectr. G\'eom. \textbf{16} (1997--1998), 33--42,
[\href{https://doi.org/10.5802/tsg.195}{\tt 10.5802/tsg.195}].

\bibitem[AAGBL]{AlvarezEtAlGlobal}
E. \'Alvarez, L. \'Alvarez-Gaum\'e, J. L. F. Barb\'on and Y. Lozano,
\textit{Some global aspects of duality in string theory},
Nucl. Phys. B \textbf{415} (1994), 71--100,
[\href{https://doi.org/10.1016/0550-3213(94)90067-1}{\tt 10.1016/0550-3213(94)90067-1}].

\bibitem[AB]{AmmannBar}
B. Ammann and C. B\"ar,
\textit{The Dirac Operator on Nilmanifolds and Collapsing Circle Bundles},
Ann. Global Anal. Geom. \textbf{16} (1998), 221--253,
[\href{https://doi.org/10.1023/A:1006553302362}{\tt 10.1023/A:1006553302362}].

\bibitem[BEM]{BouwknegtEvslinMathai}
P. Bouwknegt, J. Evslin and V. Mathai,
\textit{T-Duality: Topology Change from H-flux},
Commun. Math. Phys. \textbf{249} (2004), 383--415,
[\href{https://doi.org/10.1007/s00220-004-1115-6}{\tt 10.1007/s00220-004-1115-6}].

\bibitem[BHO]{BergshoeffHullOrtin}
E. Bergshoeff, C. Hull and T. Ort\'in,
\textit{Duality in the Type--II Superstring Effective Action},
Nucl. Phys. B \textbf{451} (1995), 547--575,
[\href{https://doi.org/10.1016/0550-3213(95)00367-2}{\tt 10.1016/0550-3213(95)00367-2}].

\bibitem[BS]{BunkeSchick}
U. Bunke and T. Schick, \textit{On the topology of T-duality},
Rev. Math. Phys. \textbf{17} (2005), 77--112,
[\href{https://doi.org/10.1142/S0129055X05002315}{\tt 10.1142/S0129055X05002315}]. The theorem numbering follows [\href{https://arxiv.org/abs/math/0405132}{\tt arXiv:math/0405132v5}].

\bibitem[BJ]{BandosJulia}
I. A. Bandos and B. Julia,
\textit{Superfield T-duality rules}, JHEP \textbf{08} (2003), 032, \newline
[\href{https://doi.org/10.1088/1126-6708/2003/08/032}{\tt 10.1088/1126-6708/2003/08/032}].

\bibitem[Bu87]{Buscher1987}
T. H. Buscher,
\textit{A symmetry of the string background field equations},
Phys. Lett. B \textbf{194} (1987), 59--62,
[\href{https://doi.org/10.1016/0370-2693(87)90769-6}{\tt 10.1016/0370-2693(87)90769-6}].

\bibitem[Bu88]{Buscher1988}
T. H. Buscher,
\textit{Path-integral derivation of quantum duality
in nonlinear sigma-models},
Phys. Lett. B \textbf{201} (1988), 466--472,
[\href{https://doi.org/10.1016/0370-2693(88)90602-8}{\tt 10.1016/0370-2693(88)90602-8}].

\bibitem[CCF]{CarmeliCastonFioresi}
C. Carmeli, L. Caston and R. Fioresi,
\textit{Mathematical Foundations of Supersymmetry},
EMS Series of Lectures in Mathematics,
European Mathematical Society (2011),
[\href{https://doi.org/10.4171/097}{\tt 10.4171/097}].

\bibitem[CG]{CavalcantiGualtieri}
G. R. Cavalcanti and M. Gualtieri,
\textit{Generalized complex geometry and T-duality},
in \textit{A Celebration of the Mathematical Legacy of Raoul Bott},
CRM Proc. Lecture Notes \textbf{50},
American Mathematical Society (2010), 341--365,
[\href{https://arxiv.org/abs/1106.1747}{\tt arXiv:1106.1747}].

\bibitem[CGO]{CarrGatesOerter}
J. L. Carr, S. J. Gates Jr. and R. N. Oerter,
\textit{\(D=10\), \(N=2A\) supergravity in superspace},
Phys. Lett. B \textbf{189} (1987), 68--74,
[\href{https://doi.org/10.1016/0370-2693(87)91271-8}{\tt 10.1016/0370-2693(87)91271-8}].

\bibitem[CGNSW]{CederwallEtAl}
M. Cederwall, A. von Gussich, B. E. W. Nilsson, P. Sundell and
A. Westerberg,
\textit{The Dirichlet Super-$p$-Branes in Ten-Dimensional Type IIA
and IIB Supergravity}, Nucl. Phys. B \textbf{490} (1997), 179--201,
[\href{https://doi.org/10.1016/S0550-3213(97)00075-8}{\tt 10.1016/S0550-3213(97)00075-8}].

\bibitem[E]{Eder}
K. Eder,
\textit{Super fiber bundles, connection forms, and parallel transport},
J. Math. Phys. \textbf{62} (2021), 063506,
[\href{https://doi.org/10.1063/5.0044343}{\tt 10.1063/5.0044343}].

\bibitem[FS]{FigueroaOFarrillSanti}
J. Figueroa-O'Farrill and A. Santi,
\textit{Spencer Cohomology and 11-Dimensional Supergravity},
Commun. Math. Phys. \textbf{349}, 627--660 (2017),
[\href{https://doi.org/10.1007/s00220-016-2700-1}{\tt 10.1007/s00220-016-2700-1}].

\bibitem[FSS]{FiorenzaSatiSchreiber}
D. Fiorenza, H. Sati and U. Schreiber,
\textit{T-Duality from super Lie $n$-algebra cocycles for super $p$-branes},
Adv. Theor. Math. Phys. \textbf{22} (2018), 1209--1270,
[\href{https://doi.org/10.4310/ATMP.2018.v22.n5.a3}{\tt 10.4310/ATMP.2018.v22.n5.a3}].

\bibitem[Ga]{Gallier}
J. Gallier, \textit{Clifford Algebras, Clifford Groups, and a
Generalization of the Quaternions: The Pin and Spin Groups},
notes (2012),
\href{https://www.cis.upenn.edu/~cis6100/clifford.pdf}{University of Pennsylvania}.

\bibitem[GSS]{GSS-T}
G. Giotopoulos, H. Sati and U. Schreiber,
\textit{Super-$\mathrm{Lie}_\infty$ T-Duality and M-Theory},
Rev. Math. Phys. \textbf{38} (2026), 2550018,
[\href{https://doi.org/10.1142/S0129055X25500187}{\tt 10.1142/S0129055X25500187}].
Equation and result numbers refer to
[\href{https://arxiv.org/abs/2411.10260v2}{\tt arXiv:2411.10260v2}].

\bibitem[GSS11]{GSS-11D}
G. Giotopoulos, H. Sati and U. Schreiber,
\textit{Flux Quantization on 11-dimensional Superspace},
JHEP \textbf{07} (2024), 082,
[\href{https://doi.org/10.1007/JHEP07(2024)082}{\tt 10.1007/JHEP07(2024)082}].

\bibitem[GSS26]{GSS-Survey}
G. Giotopoulos, H. Sati and U. Schreiber,
\textit{Higher Superspace Supergravity and its IR-Completions},
[\href{https://arxiv.org/abs/2607.20312}{\tt arXiv:2607.20312}] (2026).

\bibitem[GS]{GS-IIA}
G. Giotopoulos and H. Sati,
\textit{Flux Quantization on 10D Type IIA Superspace via
Cyclification from 11D},
[\href{https://arxiv.org/abs/2606.16857}{\tt arXiv:2606.16857}]
(2026).

\bibitem[GoSS]{GolubSatiSchreiberSmallCyclification}
N. Golub, H. Sati and U. Schreiber,
\textit{On the Derivation of Twisted K-Theory from M-Theory},
[\href{https://arxiv.org/abs/2609.36048}{\tt arXiv:2609.36048}]
(2026).

\bibitem[H]{Hassan}
S. F. Hassan,
\textit{T-Duality, Space-time Spinors and R-R Fields in Curved Backgrounds},
Nucl. Phys. B \textbf{568} (2000), 145--161,
[\href{https://doi.org/10.1016/S0550-3213(99)00684-7}{\tt 10.1016/S0550-3213(99)00684-7}].

\bibitem[KR]{KulikRoiban}
B. Kulik and R. Roiban,
\textit{T-duality of the Green--Schwarz superstring},
JHEP \textbf{09} (2002), 007,
[\href{https://doi.org/10.1088/1126-6708/2002/09/007}{\tt 10.1088/1126-6708/2002/09/007}].

\bibitem[N]{Noja}
S. Noja,
\textit{On the Geometry of Forms on Supermanifolds},
Differ. Geom. Appl. \textbf{88} (2023), 101999,
[\href{https://doi.org/10.1016/j.difgeo.2023.101999}{\tt 10.1016/j.difgeo.2023.101999}].

\bibitem[Sch04]{Schreiber2004}
U. Schreiber,
\textit{On deformations of 2d SCFTs},
JHEP \textbf{06} (2004), 058, \newline 
[\href{https://doi.org/10.1088/1126-6708/2004/06/058}{\tt 10.1088/1126-6708/2004/06/058}].

\bibitem[SS18]{SatiSchreiberHigherT}
H. Sati and U. Schreiber,
\textit{Higher T-duality in M-theory via local supersymmetry},
Phys. Lett. B \textbf{781} (2018), 694--698,
[\href{https://doi.org/10.1016/j.physletb.2018.04.058}{\tt 10.1016/j.physletb.2018.04.058}].

\bibitem[SS]{SatiSchreiberFluxQuantization}
H. Sati and U. Schreiber,
\textit{Flux Quantization},
[\href{https://arxiv.org/abs/2402.18473}{\tt arXiv:2402.18473}]
(2024).

\bibitem[W]{Waldorf}
K. Waldorf, \textit{Geometric T-duality: Buscher rules in general
topology},
Ann. Henri Poincar\'e \textbf{25} (2024), 1285--1358,
[\href{https://doi.org/10.1007/s00023-023-01295-0}{\tt 10.1007/s00023-023-01295-0}].

\bibitem[Wi]{Witten}
E. Witten, \textit{String Theory Dynamics in Various Dimensions},
Nucl. Phys. B \textbf{443} (1995), 85--126,
[\href{https://doi.org/10.1016/0550-3213(95)00158-O}{\tt 10.1016/0550-3213(95)00158-O}].

\end{thebibliography}
\end{document}